\documentclass[aps,prapplied,twocolumn,superscriptaddress,amsmath,amssymb,floatfix]{revtex4-2}
\usepackage{graphicx}
\usepackage{bm}
\newcommand{\chg}[1]{#1}
\usepackage{circuitikz}
\usetikzlibrary{decorations.pathmorphing,arrows.meta}
\usepackage[colorlinks=true,allcolors=blue]{hyperref}

\begin{document}

\title{Complementary photonic heat switches beyond the Foster bound}

\author{Francesco Giazotto}
\email{francesco.giazotto@sns.it}
\affiliation{Istituto Nanoscienze-CNR, NEST-SNS, Piazza San Silvestro 12, 56127 Pisa, Italy}

\begin{abstract}
Photonic heat switches regulate the radiative energy exchanged \chg{between} two electronic reservoirs through a superconducting circuit, and represent key building blocks for heat management in cryogenic quantum technologies. Yet, how tightly such a switch can be closed while preserving its ON-state transmission has not been established. Here, we theoretically investigate broadband, non-galvanic photonic heat switches. We show that, within a lumped, lossless and reciprocal description, an inductive series switch, such as a flux-biased SQUID chain below its plasma frequency, hosts a perfectly transmitted window imposed by Foster's reactance theorem, which limits its ON/OFF contrast to $r\leq1/d$, $d$ being the junction asymmetry of the SQUIDs; the bound is exact in the inductive approximation, for arbitrary coupling capacitance and temperature. A complementary series--shunt topology, standard in microwave engineering, suppresses this leakage by impedance mismatch and, when its OFF-state plateau covers the thermal band, yields $r\simeq\eta/4d^{2}$, $\eta$ being the ON-state efficiency. For Al/AlO$_x$ tunnel junctions with sinusoidal current--phase relation, $d=1\,\%$ and negligible parasitic loads, the predicted contrast exceeds $3\times10^{3}$ with $\eta=91$--$95\,\%$ between $50$ and $100\,$mK, more than two orders of magnitude above the series-only switch. With InAs-on-insulator reservoirs, whose electron--phonon coupling and electronic heat capacity are small, the relaxation-rate contrast at $50\,$mK, based on an extrapolation of the measured electron--phonon coupling, is more than two orders of magnitude larger than with Cu reservoirs of the same volume, and ON transitions are predicted within $\simeq130\,$ns, about $150$ times faster. Our results provide design rules for photonic heat switches, routers and transistors in superconducting quantum circuits.

\end{abstract}

\maketitle


\section{Introduction}\label{sec:intro}

Heat management is a crucial issue in cryogenic quantum technologies, where dissipation and spurious heating limit the performance of superconducting qubits, detectors and low-temperature electronics~\cite{Giazotto2006,Pekola2015,Pekola2021}. At sub-kelvin temperatures, two resistors connected by dissipationless superconducting lines exchange energy through the Johnson--Nyquist noise they emit~\cite{Schmidt2004,Meschke2006,Pascal2011}. When the two resistances are matched, this photonic channel carries at most one quantum of thermal conductance, $G_Q=\pi^2k_B^2T/3h$~\cite{Meschke2006,Timofeev2009,Partanen2016}, the same universal quantum that limits heat transport by phonons through ballistic channels~\cite{Rego1998,Schwab2000}, and, at sufficiently low temperatures, it dominates over electron--phonon relaxation in weakly coupled conductors~\cite{Giazotto2006,Pekola2021}. Photonic heat transport has since been exploited for remote thermalization over macroscopic distances~\cite{Partanen2016}, for tunable heat sinks and refrigerators of superconducting resonators~\cite{Tan2017,Partanen2018}, and for heat rectification in nonlinear circuits~\cite{Ruokola2009,Senior2020}. Notably, the photonic channel does not require any galvanic contact between the reservoirs~\cite{Battisti2025}.

Mastering heat currents with an accuracy comparable to that achieved for charge currents is the goal of phononics~\cite{Li2012} and, at cryogenic temperatures, of phase-coherent caloritronics~\cite{MartinezPerez2014JLTP,Fornieri2017,Hwang2020}. The latter builds on the prediction by Maki and Griffin that the quasiparticle heat current through a temperature-biased Josephson junction depends on the superconducting phase~\cite{MakiGriffin1965,Golubev2013}. Josephson heat interferometers~\cite{GiazottoAPL2012,Giazotto2012,Fornieri2016}, thermal diffractors~\cite{MartinezPerez2014NC}, $0$--$\pi$ thermal Josephson junctions~\cite{Fornieri2017NN}, heat diodes~\cite{FornieriAPL2014,MartinezPerez2015} and thermal routers~\cite{Timossi2018} have been demonstrated, and thermal logic has been proposed~\cite{Paolucci2018}. The photonic switches discussed here transfer the same philosophy to the electromagnetic channel, where the phase sets a Josephson inductance rather than a quasiparticle current and the reservoirs can be fully decoupled galvanically.

\begin{figure*}[t]
  \centering
  \includegraphics[width=\textwidth]{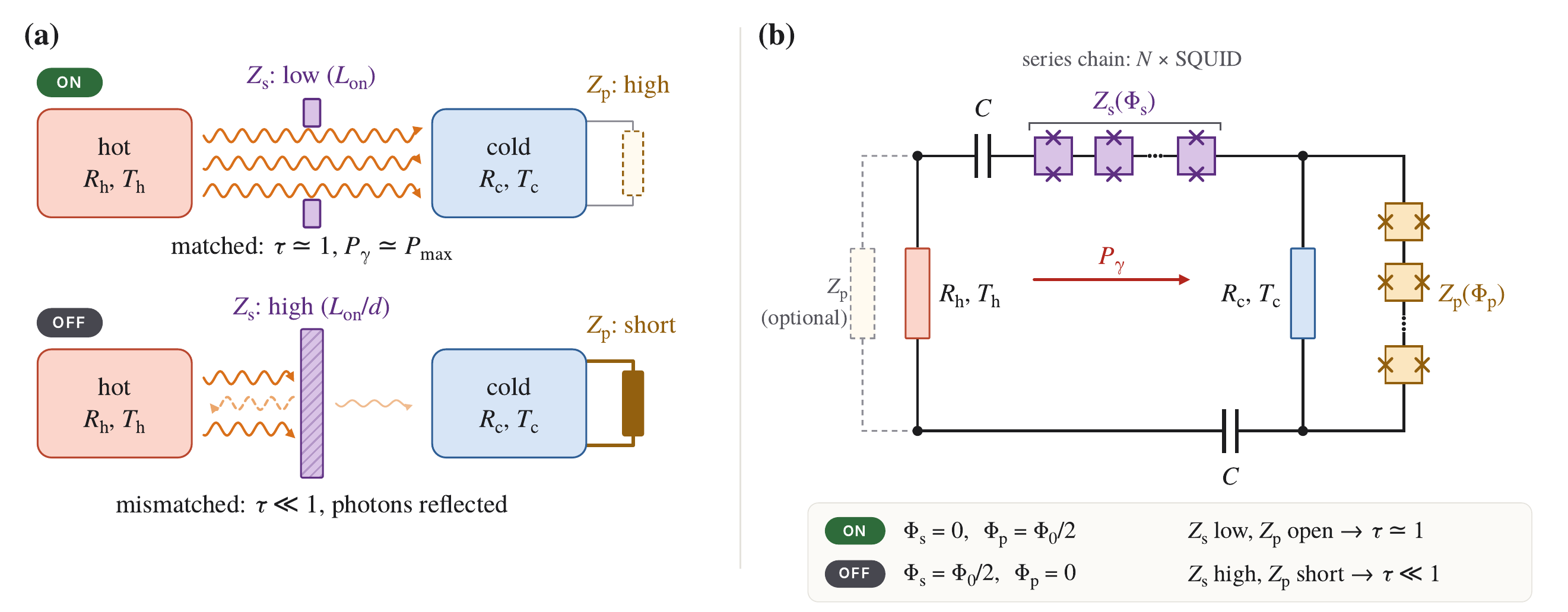}
  \caption{(a) Concept of the photonic heat switch. Two electronic reservoirs exchange thermal photons through a superconducting circuit whose impedance is tunable. In the ON state the series element is a small inductance and the loop is impedance matched: photons emitted by the hot reservoir are absorbed by the cold one ($\tau\simeq1$). In the OFF state the series impedance is large and a shunt short-circuits the cold reservoir: the loop is strongly mismatched, most photons are reflected back to the hot reservoir, and only a weak residual leak survives ($\tau\ll1$). (b) Circuit implementation. Two resistive reservoirs $R_{h}$ and $R_c$ at temperatures $T_h>T_c$ form a floating loop with two coupling capacitors $C$ and a series chain of $N$ SQUIDs (impedance $Z_s$; crosses mark the Josephson junctions). A shunt chain $Z_p$ is connected across the cold reservoir; a second shunt across the hot reservoir (dashed) is optional and is discussed in Appendix~\ref{sec:hot}. Series and shunt chains are biased in antiphase: in the ON state the series chain is at its minimum inductance and the shunt at its maximum, and vice versa in the OFF state. Removing $Z_p$ yields the conventional series-only switch. The box summarizes the flux biases of the two states.}
  \label{fig:circuit}
\end{figure*}

Inserting a tunable element in the circuit turns this channel into a heat valve. \chg{Heat valves based on flux-biased SQUIDs}~\cite{Meschke2006,Timofeev2009}, superconducting qubits embedded between resonators~\cite{Ronzani2018,Gubaydullin2022}, Cooper-pair transistors~\cite{Maillet2020}, and, more recently, Josephson field-effect transistors (JoFETs) on the InAs-on-insulator (InAsOI) platform~\cite{Battisti2025} have been demonstrated. In the latter device the reservoirs are coupled through a fully non-galvanic, capacitive circuit, and the cold-reservoir temperature was modulated by about $45\,$mK~\cite{Battisti2025}. In all cases the operating principle is the one sketched in Fig.~\ref{fig:circuit}(a): the control variable changes the impedance of the photonic channel, switching it between an impedance-matched (transmitting) and a mismatched (reflecting) configuration. Such flux- or gate-controlled valves are sometimes referred to as photonic heat transistors~\cite{Ojanen2008,Battisti2025}. Here, we adopt the term \emph{switch}, and reserve \emph{transistor} for three-terminal devices in which a heat current is controlled by the heat (or temperature) of a third terminal with thermal gain $A_{\rm th}=|\partial P_c/\partial P_g|>1$, where $P_c$ is the power reaching the collector and $P_g$ the power injected into the control terminal~\cite{Li2006,BenAbdallah2014,Joulain2016,Fornieri2016PRB,Pioldi2025}.

So far, theoretical analyses have focused on the modulation amplitude or rectification of specific devices~\cite{Ojanen2008,Bosisio2016,Tam2023,Thomas2019,Marchegiani2021}. Yet, the questions that matter for a \emph{switch} have not been addressed in general terms: how strongly the channel can be closed while preserving the ON-state transmission, what bounds this ratio, and which circuit topology approaches it. In the broader literature on thermal switches, the corresponding figure of merit is the switch ratio $G_{\rm on}/G_{\rm off}$~\cite{Wehmeyer2017}, which coincides with the contrast $r$ used here.

Here, we theoretically investigate broadband, non-galvanic photonic heat switches and derive general design rules for them. Series--shunt topologies are standard in microwave engineering~\cite{Pozar2012} and have been realized with Josephson elements as on-chip switches and variable couplers with bandwidths of up to a few GHz~\cite{Naaman2016,Pechal2016,Chang2020,Zhao2026}. These devices are characterized by their insertion loss and isolation over a target band. A heat switch, instead, must act on a thermal spectrum spanning several decades in frequency, and its figure of merit is the transmission weighted by the Planck kernel. The problem is also related to the Bode--Fano limits on the broadband matching of passive networks~\cite{Bode1945,Fano1950}, but the bound derived here is of a different kind: it compares the ON and OFF configurations of the same network, weighted by the thermal kernel. We identify the Foster window as a thermal leakage channel of lumped reactive series switches, which sets the bound $r\leq1/d$, and show that a standard series--shunt topology suppresses it, yielding $r\simeq1/4d_s^2$ and, at fixed ON-state efficiency, $r_{\max}\propto d^{-4}$. The novelty of this work \chg{therefore lies not} in the circuit topology, but in the identification of a constraint on the broadband thermal contrast and in scaling laws that can be used directly as design rules for caloritronic devices. Section~\ref{sec:model} introduces the model and the figures of merit, Secs.~\ref{sec:foster} and \ref{sec:compl} analyze the series-only and complementary switches, Sec.~\ref{sec:inasoi} evaluates implementations on InAsOI, including their dynamics, and Sec.~\ref{sec:chain} discusses the validity of the linear-circuit description and the role of SQUID chains. Derivations are collected in the Appendices.

\section{Model and figures of merit}\label{sec:model}

We consider the circuit of Fig.~\ref{fig:circuit}(b). The photons that carry heat between the reservoirs have energies of order $k_BT$. On a logarithmic frequency scale, the one-dimensional Planck spectrum $\hbar\omega^2n(\omega)$ peaks at $\hbar\omega\simeq1.6\,k_BT$~\cite{Pekola2021}, and the conductance kernel $K$ introduced below extends over a few $k_BT$: its median lies at $\hbar\omega\simeq1.8\,k_BT$ and $92\,\%$ of its weight lies below $5k_BT$~\cite{Pascal2011}. We therefore define the thermal photon wavelength as the guided wavelength at the characteristic frequency $f_T=k_BT/h$,
\begin{equation}
  \lambda_{\rm th}=\frac{c}{\sqrt{\epsilon_{\rm eff}}\,f_T}=\frac{hc}{\sqrt{\epsilon_{\rm eff}}\,k_BT},
  \label{eq:lambda}
\end{equation}
where $c$ is the speed of light in vacuum. The effective permittivity $\epsilon_{\rm eff}$ describes planar lines lying at the interface between the substrate, of relative permittivity $\epsilon_r$, and vacuum. In the quasi-static approximation, $\epsilon_{\rm eff}\simeq(\epsilon_r+1)/2$~\cite{Simons2001}. For the InAsOI heterostructure, grown on a GaAs substrate~\cite{PaghiAFM2025,Battisti2024}, $\epsilon_r\simeq13$~\cite{Blakemore1982} and $\epsilon_{\rm eff}\simeq7$, so that $\lambda_{\rm th}\simeq1.8\,$cm at $T=300\,$mK. A circuit much smaller than $\lambda_{\rm th}$ can be described by lumped elements~\cite{Pascal2011}; the precise condition is derived in Appendix~\ref{sec:validity}. The net power flowing from the hot reservoir (electronic temperature $T_h$) to the cold one ($T_c$) is
\begin{equation}
  P_\gamma=\int_0^\infty\frac{d\omega}{2\pi}\,\hbar\omega\,\tau(\omega)\left[n_h(\omega)-n_c(\omega)\right],
  \label{eq:P}
\end{equation}
as derived in Refs.~\cite{Schmidt2004,Ojanen2008,Pascal2011},
with $n_i(\omega)=[\exp(\hbar\omega/k_BT_i)-1]^{-1}$ ($i=h,c$) the Bose--Einstein distribution and $\tau(\omega)$ the photonic transmission coefficient. For lossless series and shunt elements,
\begin{equation}
  \tau(\omega)=\frac{4\,{\rm Re}\,Z_h^{\rm eff}\,{\rm Re}\,Z_c^{\rm eff}}{\left|Z_h^{\rm eff}+Z_c^{\rm eff}+Z_s+2/(i\omega C)\right|^2},\quad
  Z_{i}^{\rm eff}=\frac{R_{i}Z_{p,i}}{R_{i}+Z_{p,i}} .
  \label{eq:tau}
\end{equation}
Here $Z_{p,i}$ is the impedance of the shunt across reservoir $i$, with $Z_{p,i}\to\infty$ (i.e., $Z_i^{\rm eff}=R_i$) when no shunt is present, $Z_s$ is the impedance of the series chain, and $2/(i\omega C)$ accounts for the two coupling capacitors. Equation~(\ref{eq:tau}) requires the series and shunt elements to be lossless. A dissipative element would also be a noise source, which must be included according to the fluctuation--dissipation theorem~\cite{Pascal2011}; its impedance alone would not be sufficient. A chain of $N$ identical SQUIDs has
\begin{equation}
  Z_s(\omega)=\left[\frac{1}{i\omega L_s(\Phi_s)}+\frac{i\omega C_J}{N}\right]^{-1},\qquad
  L_s(\Phi)=\frac{N\Phi_0}{2\pi I_c(\Phi)},
  \label{eq:Zs}
\end{equation}
where $C_J$ is the capacitance of each SQUID, $\Phi_s$ the flux threading each loop, $\Phi_0=h/2e$ the flux quantum, and $I_c(\Phi)=I_{c0}\sqrt{\cos^2(\pi\Phi/\Phi_0)+d^2\sin^2(\pi\Phi/\Phi_0)}$ the critical current of each SQUID~\cite{Barone1982,Tinkham1996,Clarke2004} (sinusoidal current--phase relation and negligible loop inductance; a finite loop inductance replaces $d$ by an effective asymmetry within the low-frequency inductive description, Sec.~\ref{sec:chain}). Throughout this work we assume sinusoidal current--phase relations, which are an excellent approximation for the Al/AlO$_x$ tunnel junctions considered here; the role of higher harmonics will be addressed elsewhere.

Here $I_{c0}=I_{a}+I_{b}$ is the maximum critical current of a SQUID formed by two junctions $a$ and $b$ with critical currents $I_a$ and $I_b$, reached at $\Phi=0$, and $d=(I_a-I_b)/(I_a+I_b)$ is the junction asymmetry, which sets the minimum critical current $I_c(\Phi_0/2)=d\,I_{c0}$. We write $L_{\rm on}\equiv L_s(0)=N\Phi_0/2\pi I_{c0}$ and $L_{\rm off}\equiv L_s(\Phi_0/2)=L_{\rm on}/d$. The shunt chain $Z_p$ has the same form, with flux $\Phi_p$ and inductances $L_p^{\min}$ (minimum) and $L_p^{\max}=L_p^{\min}/d_p$ (maximum), where $d_p$ is the asymmetry of the shunt SQUIDs. When the two chains must be distinguished, we denote the asymmetry of the series SQUIDs by $d_s$.

In linear response around $T_h=T_c=T$, the photonic thermal conductance is $G_\gamma=\partial P_\gamma/\partial T_h=k_B\int_0^\infty\frac{d\omega}{2\pi}\tau(\omega)K(\hbar\omega/k_BT)$, with $K(x)=x^2e^x/(e^x-1)^2$. For perfect transmission, $\tau\equiv1$, one obtains the thermal conductance quantum $G_Q=\pi^2k_B^2T/3h$, the maximum conductance of a single photonic channel, and the maximum power $P_{\rm max}=\pi^2k_B^2(T_h^2-T_c^2)/6h$. We denote by $G_{\rm on}$ and $G_{\rm off}$ the values of $G_\gamma$ in the ON and OFF states of the switch. Hereafter, we set $R_h=R_c=R$. When the reactive impedances of the loop are negligible, a mismatch reduces the ON-state transmission by the factor $4R_hR_c/(R_h+R_c)^2$, e.g., by less than $1\,\%$ for a $20\,\%$ difference. In the complementary switch it also shifts the characteristic frequencies set by $R_h$ and $R_c$ and modifies the mismatch produced by the shunt. We take $R$ independent of temperature, as expected for degenerately doped reservoirs, an assumption that should be verified experimentally in the relevant temperature range. We characterize the switch by four distinct figures of merit:
(a) the \emph{intrinsic contrast} $r\equiv r_G(T)=G_{\rm on}/G_{\rm off}$, the ratio of the photonic conductances linearized around $T_h=T_c=T$, which is always quoted together with the temperature $T$;
(b) the \emph{relaxation-rate contrast}
\begin{equation}
r_{\rm eff}(T)=\frac{G_{\rm on}+G_{\rm ep}+G_{\rm par}^{\rm on}}{G_{\rm off}+G_{\rm ep}+G_{\rm par}^{\rm off}},
\label{eq:reff}
\end{equation}
also linearized at a single temperature $T$, which includes the electron--phonon conductance $G_{\rm ep}$ (defined in Sec.~\ref{sec:inasoi}) and any parasitic thermal conductance $G_{\rm par}$ of the cold reservoir to the bath, which may differ in the two states. It is the contrast accessed by relaxation-time measurements [Eq.~(\ref{eq:ratio})], but not the only one observable in experiments: calibrated calorimetric measurements can access $G_{\rm on}$ and $G_{\rm off}$ directly, even when $G_{\rm ep}$ dominates;
(c) the \emph{nonlinear power ratio} $r_P(T_h,T_c)=P_{\rm on}(T_h,T_c)/P_{\rm off}(T_h,T_c)$, with both powers evaluated at the same pair of temperatures; and
(d) the \emph{temperature modulation} $\Delta T_c=T_c^{\rm on}-T_c^{\rm off}$, the difference between the steady-state temperatures of the cold reservoir in the two states at fixed $T_h$ and bath temperature $T_b$ (Sec.~\ref{sec:inasoi}).
The first two are linear-response quantities defined at one temperature, whereas $r_P$ and $\Delta T_c$ describe switching between two states at different temperatures; the four are not interchangeable. In addition, we use the \emph{ON-state efficiency} $\eta=G_{\rm on}/G_Q$, or $P_{\rm on}/P_{\rm max}$ beyond linear response; the \emph{crossover temperature} $T^*$, defined by $G_Q(T^*)=G_{\rm ep}(T^*)$; and the \emph{relaxation time} $\tau_{\rm rel}=C_e/(G_\gamma+G_{\rm ep})$, set by the electronic heat capacity $C_e$ of the cold reservoir rather than by the electrical time constant $L_{\rm on}/R$ (Sec.~\ref{sec:dyn}). The nonlinear transitions between the two steady states are characterized instead by $t_{90}$, the time needed to complete $90\,\%$ of the temperature swing.
Reciprocity, $P_\gamma(T_h,T_c)=-P_\gamma(T_c,T_h)$, holds for linear elements whose parameters do not depend on temperature, so that $\tau(\omega)$ is unchanged when $T_h$ and $T_c$ are exchanged. \chg{Linearity alone does not guarantee it} if, e.g., $R$ or the Josephson inductances vary with the reservoir temperatures. Within these assumptions it provides an experimental consistency check.

\section{Leakage of reactive series switches}\label{sec:foster}

We first consider the conventional switch without shunts ($Z_{p,i}\to\infty$, so that $Z_h^{\rm eff}=Z_c^{\rm eff}=R$) and with a lossless series chain, $Z_s=iX_s$. From Eq.~(\ref{eq:Zs}), its reactance is
\begin{equation}
  X_s(\omega)={\rm Im}\,Z_s(\omega)=\frac{\omega L_s}{1-\omega^2/\omega_J^2},\qquad \omega_J=\sqrt{\frac{N}{L_sC_J}},
  \label{eq:Xs}
\end{equation}
where $\omega_J$ is the plasma frequency of each SQUID. In the relevant range $\omega\ll\omega_J$ the chain is purely inductive, $X_s\simeq\omega L_s$, with $L_s=L_{\rm on}$ or $L_{\rm off}$ depending on the state. Equation~(\ref{eq:tau}) then reduces to
\begin{equation}
  \tau(\omega)=\frac{4R^2}{4R^2+X(\omega)^2},\qquad X(\omega)=X_s(\omega)-\frac{2}{\omega C},
  \label{eq:tauseries}
\end{equation}
where $X(\omega)$ is the total reactance of the loop. Equation~(\ref{eq:tauseries}) makes the physics transparent: photons are fully transmitted ($\tau=1$) at any frequency where the loop reactance vanishes, and they are blocked ($\tau\ll1$) only where $|X|\gg2R$. A good OFF state therefore requires $|X(\omega)|\gg2R$ over the whole thermal band.

For the class of inductive series switches considered here, however, the low- and high-frequency limits of the loop reactance enforce at least one transmission window. At low frequency the coupling capacitors dominate and $X\to-\infty$. At higher frequency the OFF-state SQUID chain, a large inductance $L_{\rm off}$, dominates and $X\simeq\omega L_{\rm off}>0$. Foster's reactance theorem states that the reactance of a lossless two-terminal network increases monotonically with frequency, $dX/d\omega>0$, between any two consecutive poles~\cite{Foster1924}. A general $LC$ network can therefore have several poles and zeros. For our loop, the first pole above $\omega=0$ is the plasma pole $\omega_J$ of Eq.~(\ref{eq:Xs}), so that below $\omega_J$ the reactance $X$ crosses zero exactly once, at the series-resonance frequency $\omega_0=[L_{\rm off}(C+2C_J/N)/2]^{-1/2}\simeq(L_{\rm off}C/2)^{-1/2}$, where the correction $2C_J/NC\simeq4\times10^{-5}$ is negligible for our parameters. There the loop is perfectly matched and $\tau(\omega_0)=1$, however large $L_{\rm off}$ is, as long as it remains finite and the chain responds linearly: \emph{the OFF state of an inductive series switch always contains a perfectly transmitted frequency.} A galvanic loop without capacitors behaves in the same way, with the transparent point at $\omega_0=0$ where $X(0)=0$.

For realistic parameters the transparent region lies below the thermal frequency $k_BT/\hbar$, so that the leaking photons are in the classical (Rayleigh--Jeans) limit, where each mode carries the energy $k_BT$ by equipartition. The kernel then reduces to $K\simeq1$, and $G_{\rm off}\simeq(k_B/2\pi)\int_0^\infty\tau\,d\omega$. For $\omega\ll\omega_J$ the loop reactance has the form $X(\omega)=a\omega-b/\omega$, with $a=L_{\rm off}$ and $b=2/C$, and the integral can be computed exactly (Appendix~\ref{app:leak}):
\begin{align}
\int_0^\infty\frac{4R^2\,d\omega}{4R^2+(a\omega-b/\omega)^2} & \nonumber 
\\=\frac{1}{2a}\int_{-\infty}^{\infty}\left[1+\frac{u}{\sqrt{u^2+4ab}}\right]&\frac{4R^2\,du}{4R^2+u^2}=\frac{\pi R}{a}.
\label{eq:glasser}
\end{align}
The result does not depend on the coupling capacitance $C$, and is a special case of Glasser's master theorem~\cite{Glasser1983}. Hence
\begin{equation}
  G_{\rm off}\simeq\frac{k_BR}{2L_{\rm off}},\qquad
  \frac{G_{\rm off}}{G_Q}\simeq\frac{3hR}{2\pi^2k_BT\,L_{\rm off}}.
  \label{eq:leak}
\end{equation}
The shape of the window depends on the damping of the series resonance, $\omega_0/\Gamma$, with $\Gamma=R/L_{\rm off}$. When the resonance is underdamped, $\omega_0\gg\Gamma$, the reactance can be expanded as $X\simeq2L_{\rm off}(\omega-\omega_0)$, and Eq.~(\ref{eq:tauseries}) becomes a Lorentzian of unit height and half-width $\Gamma$,
\begin{equation}
  \tau(\omega)\simeq\left[1+\frac{(\omega-\omega_0)^2}{\Gamma^2}\right]^{-1},
  \label{eq:lor}
\end{equation}
whose integral, $\pi\Gamma$, reproduces Eq.~(\ref{eq:leak}). For the parameters of Fig.~\ref{fig:spectra}, instead, $\omega_0/\Gamma\simeq0.22$ and the resonance is strongly overdamped. The transparent region is then a broad band-pass, which extends from $1/RC\simeq2\pi\times11\,$MHz, where the capacitive reactance equals $2R$, to $2R/L_{\rm off}\simeq2\pi\times0.87\,$GHz, where the inductive one does [flat part of the red curve in Fig.~\ref{fig:spectra}(a)]. Equation~(\ref{eq:leak}) holds in both cases. The galvanic loop gives the same result: there the window is half a Lorentzian centered at $\omega=0$, of twice the width. The classical approximation requires $\hbar\omega\ll k_BT$ over the part of the spectrum that determines $G_{\rm off}$, i.e., the window must lie well below the thermal frequency: a sufficient condition is $\max(\omega_0,2\Gamma)\ll k_BT/\hbar$, which for the overdamped case of Fig.~\ref{fig:spectra} reduces to $\Gamma\ll k_BT/\hbar$, or $d\ll\alpha$ with $\alpha$ defined in Eq.~(\ref{eq:alpha}) below. For the parameters of Fig.~\ref{fig:spectra}, $d/\alpha\simeq0.42$, $0.21$ and $0.069$ at $50$, $100$ and $300\,$mK, and Eq.~(\ref{eq:leak}) exceeds the full thermal integral by $29$, $17$ and $7\,\%$, respectively, because the Lorentzian tails of the window, $\tau\simeq(2R/\omega L_{\rm off})^2$, extend into the quantum region, where photons are exponentially suppressed. The classical estimate therefore overestimates the leakage, so that Eq.~(\ref{eq:bound}) below slightly underestimates the actual contrast. The upper limit $1/d$ derived below is nevertheless exact in the inductive approximation (Appendix~\ref{app:exact}). For a galvanic loop, $L_{\rm off}=L_{\rm on}/d$ implies $\tau_{\rm off}(\omega)=\tau_{\rm on}(\omega/d)$, and the substitution $\omega=du$ gives $G_{\rm off}=d\,k_B\int_0^\infty\frac{du}{2\pi}\tau_{\rm on}(u)K(\hbar du/k_BT)\geq d\,G_{\rm on}$, since $K(x)$ decreases monotonically and $d<1$. Hence $r\leq1/d$ exactly, at any temperature. In Appendix~\ref{app:exact} we show that the same inequality holds exactly also with coupling capacitors of arbitrary value, as long as the junction capacitances are neglected: increasing $L$ narrows the transmission in proportion to $1/L$, but shifts it toward lower frequencies, where the thermal kernel is larger, so that $L\,G_\gamma$ increases with $L$. Finite junction capacitances make the analytic treatment considerably more involved. The full numerical calculation, which includes them, gives $r\,d\leq0.77$ for chains with $N=5$ and $10$, $I_{c0}=0.5$--$20\,\mu$A, $C_J=10$--$50\,$fF, $10^{-3}\leq d\leq0.3$ and $20\leq T\leq500\,$mK. Equation~(\ref{eq:leak}) has two notable features. First, the relative leakage $G_{\rm off}/G_Q$ grows as the temperature is \emph{lowered}, because the transparent window has a fixed width while the thermal band shrinks. Second, it does not depend on $C$: changing the coupling capacitance only reshapes the window.

\subsection{Bound on the contrast}\label{sec:bound}

A larger $L_{\rm off}$ reduces the leakage, but for a SQUID chain $L_{\rm off}=L_{\rm on}/d$, so a larger $L_{\rm off}$ also means a larger $L_{\rm on}$. In the ON state the series inductance cuts off the high-frequency part of the thermal spectrum above $\omega\simeq2R/L_{\rm on}$. It is convenient to measure $L_{\rm on}$ through the dimensionless parameter
\begin{equation}
  \alpha=\frac{k_BTL_{\rm on}}{\hbar R},
  \label{eq:alpha}
\end{equation}
so that for $\alpha\sim1$ the ON-state cutoff falls at the thermal frequency. As shown in Appendix~\ref{app:eta}, the ON-state efficiency $\eta(\alpha)=G_{\rm on}/G_Q$ decreases from $1$ for $\alpha\to0$ to $\eta\simeq3/\pi\alpha$ for $\alpha\gg1$, while the OFF-state leakage of Eq.~(\ref{eq:leak}) becomes $G_{\rm off}/G_Q\simeq3d/\pi\alpha$. Their ratio gives the contrast
\begin{equation}
  r=\frac{G_{\rm on}}{G_{\rm off}}\simeq\frac{\pi\,\alpha\,\eta(\alpha)}{3\,d}\le\frac{1}{d}.
  \label{eq:bound}
\end{equation}
The product $\alpha\eta(\alpha)$ increases monotonically with $\alpha$ and saturates at $3/\pi$ for $\alpha\to\infty$, where $r\to1/d$. Indeed, with $y=\alpha x$, Eq.~(\ref{eq:etaalpha}) gives $\alpha\eta(\alpha)=(3/\pi^2)\int_0^\infty dy\,K(y/\alpha)/(1+y^2/4)$, which increases with $\alpha$ because $K$ decreases monotonically, and tends to $(3/\pi^2)\,\pi=3/\pi$ since $K(0)=1$. The upper limit $1/d$ is therefore approached only when the ON state is itself almost closed.

The physical origin of this limit is simple. Increasing $L_{\rm on}$ at fixed $d$ raises $L_{\rm off}=L_{\rm on}/d$ in proportion, and the OFF-state leakage of Eq.~(\ref{eq:leak}) decreases as $1/L_{\rm on}$. As long as $\alpha\ll1$, the ON state is barely affected and the contrast grows linearly with $\alpha$. When $\alpha\gtrsim1$, however, the ON-state cutoff $2R/L_{\rm on}$ falls below the thermal frequency, and the ON state turns into a transmission window of the same kind as the OFF state: a Lorentzian of width $\propto R/L_{\rm on}$ filled with classical photons. In this limit both conductances decrease as $1/L_{\rm on}$, $G_{\rm on}\simeq k_BR/2L_{\rm on}$ and $G_{\rm off}\simeq k_BR/2L_{\rm off}$. Their ratio, $L_{\rm off}/L_{\rm on}=1/d$, no longer depends on $L_{\rm on}$. Making the series element more inductive therefore cannot improve the contrast beyond $1/d$: it only closes both states at the same rate. In practice, for a useful ON state, $\eta=0.9$ ($0.99$), one needs $\alpha=0.27$ ($0.072$), and the contrast is approximately limited to $r\simeq0.25/d$ ($0.075/d$). In this inductive broadband approximation, which uses the classical estimate of $G_{\rm off}$ in Eq.~(\ref{eq:leak}), a series-only SQUID switch with $d=1\,\%$ is thus limited to $r\simeq25$ for $\eta=0.9$. This value is an estimate rather than an exact bound for every capacitively coupled circuit. We refer to this limit as the \emph{Foster bound}.

\textit{Scope of the bound.} Equation~(\ref{eq:bound}) is derived for circuits that satisfy the following conditions: (a) the circuit connecting the two reservoirs is passive, linear, reciprocal and lossless, the only dissipative elements being the reservoir resistances $R$; (b) it is small compared with the thermal wavelength, so that a lumped-element description applies (Appendix~\ref{app:lumped}); (c) the switching element is a purely reactive two-terminal element in series with the loop, with no shunt across the reservoirs; (d) its OFF state retains a finite inductance, related to the ON one by $L_{\rm off}=L_{\rm on}/d$; (e) the relevant frequencies lie below the first pole of the loop reactance, here the plasma frequency $\omega_J$; (f) the residual OFF-state window lies mainly in the Rayleigh--Jeans region, $\max(\omega_0,2\Gamma)\ll k_BT/\hbar$, which reduces to $\Gamma\ll k_BT/\hbar$, i.e., $d\ll\alpha$, in the overdamped case. Conditions (a)--(e) guarantee a single perfectly transmitted frequency below $\omega_J$; neglecting the plasma pole, $X=a\omega-b/\omega$ and the integral of Glasser's theorem, Eq.~(\ref{eq:glasser}), holds exactly, while (f) turns this integral into the conductance of Eq.~(\ref{eq:leak}). Condition (f) is needed only for this estimate: under (a)--(e), the inequality $r\leq1/d$ holds exactly at any temperature when the junction capacitances are neglected (Appendix~\ref{app:exact}); with finite $C_J$ the bound still holds, but its proof is considerably more involved and is not reported here, and the numerical calculations, which include $C_J$, confirm it. Within this class, the bound does not depend on $C$ or $N$, while $C_J$ enters only through the plasma pole. Flux-biased SQUID chains operated below their plasma frequency belong to it.

The bound does not apply automatically outside this class. Distributed elements and networks with several internal resonances have more than one zero of $X$, each with its own transmission window, so that their leakage must be evaluated case by case. Resistive switching elements are not Foster reactances and escape the bound at the cost of absorption. Shunt elements and multiport networks, including switches coupled through mutual inductances to other circuits, change the impedance seen by the reservoirs, as the complementary topology of Sec.~\ref{sec:compl} shows. Active and nonreciprocal elements are not covered by the derivation either. Finally, an OFF element that \chg{is} purely capacitive at all frequencies would move the zero of $X$ to $\omega\to\infty$, but \chg{such an element} cannot be realized with a flux-tunable Josephson inductance.

\begin{figure}[!t]
  \centering
  \includegraphics[width=\columnwidth]{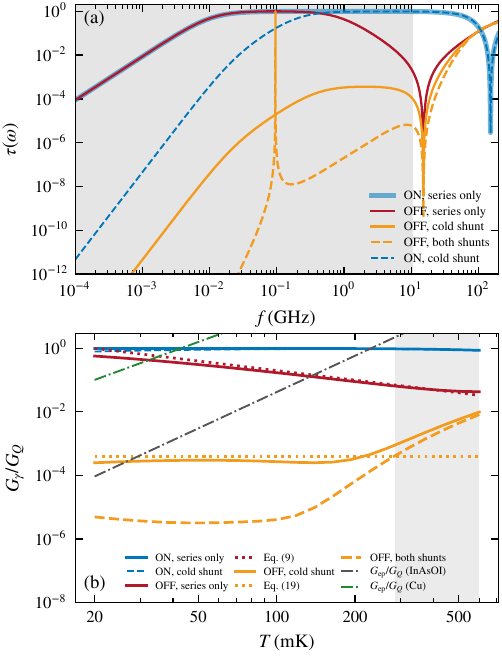}
  \caption{(a) Transmission spectra of the SQUID-based switch for the parameters given in the text. Curves show the series-only switch (thick blue, ON; red, OFF), the OFF state of the complementary switch with a cold-side shunt (orange solid) and with shunts on both reservoirs (orange dashed; Appendix~\ref{sec:hot}), and the ON state with a cold-side shunt (blue dashed). The shaded area marks the thermal band $hf<5k_BT$ at $T=100\,$mK. The narrow spike of the switch with both shunts near $0.1\,$GHz is the rematched Foster resonance (Appendix~\ref{sec:hot}); despite its small width, it carries a sizable part of the two-shunt leakage below $\sim100\,$mK. (b) Linear photonic conductance normalized to $G_Q$. Dotted lines are Eq.~(\ref{eq:leak}) (red) and Eq.~(\ref{eq:leakc}) (orange). The dash-dotted lines are the electron--phonon conductances of an InAsOI (gray) and a Cu (green) reservoir of volume $1.2\,\mu{\rm m}^3$. The shaded area marks $T>286\,$mK, where even the $N=10$ chain of Sec.~\ref{sec:chain} falls below $\Delta U/k_BT=10$.}
  \label{fig:spectra}
\end{figure}

Figure~\ref{fig:spectra} illustrates this for a chain of $N=5$ SQUIDs with $I_{c0}=3\,\mu$A ($L_{\rm on}=0.55\,$nH), $C_J=10\,$fF, $d=1\,\%$, $R=150\,\Omega$ and $C=100\,$pF. In the OFF state [Fig.~\ref{fig:spectra}(a)] the series-only switch is fully transparent around $\omega_0/2\pi\simeq0.1\,$GHz. Its conductance [Fig.~\ref{fig:spectra}(b)] follows Eq.~(\ref{eq:leak}) within $\sim20\,\%$ at $T\gtrsim100\,$mK, and the contrast is only $r=3.2$, $5.8$ and $15.5$ at $50$, $100$ and $300\,$mK. This is qualitatively consistent with the moderate modulation depths reported for flux-tunable photonic valves~\cite{Meschke2006,Timofeev2009}.

\section{Complementary series--shunt switch}\label{sec:compl}

\subsection{Principle}\label{sec:compl_principle}

Section~\ref{sec:foster} shows that the weakness of a reactive series switch lies around $\omega_0$, where the loop reactance vanishes and nothing in the series branch can stop the photons. A shunt element driven in antiphase with the series element, as in microwave series--shunt switches~\cite{Pozar2012,Naaman2016,Zhao2026}, blocks the transmission precisely there. Compared with those circuits, three features are specific to the thermal problem: the spectrum extends from the MHz range to tens of GHz, and the critical frequency is the low-frequency Foster resonance set by the coupling capacitors; the loads are the reservoir resistances themselves, which the shunt mismatches at this resonance, leading to the $d_s^{-2}$ scaling derived below; and the observables are thermal, so that the measurable contrast also depends on the electron--phonon coupling and on the heat capacity of the reservoirs (Sec.~\ref{sec:inasoi}).

We add a shunt chain of SQUIDs across the \emph{cold} reservoir [Fig.~\ref{fig:circuit}(b)]. It has the same form as Eq.~(\ref{eq:Zs}) and, for $\omega$ well below its plasma frequency, behaves as an inductance $L_p(\Phi_p)$. The shunt has its own flux bias $\Phi_p$ and is operated in antiphase with the series chain. In the ON state, $\Phi_s=0$ and $\Phi_p=\Phi_0/2$: the series inductance is minimal ($L_{\rm on}$) and the shunt inductance maximal ($L_p^{\max}$), so that the shunt represents a large impedance in parallel with $R_c$ and barely perturbs the matched loop. In the OFF state, instead, $\Phi_s=\Phi_0/2$ and $\Phi_p=0$: the series inductance is maximal ($L_{\rm off}$) and the shunt inductance minimal ($L_p^{\min}$), thereby short-circuiting $R_c$. We denote by $d_s$ and $d_p$ the junction asymmetries of the series and shunt SQUIDs, respectively, so that $L_{\rm off}=L_{\rm on}/d_s$ and $L_p^{\max}=L_p^{\min}/d_p$. In the numerical examples the two chains are nominally identical, $d_s=d_p=d$.

\subsection{Effective impedance of the shunted reservoir}

The cold reservoir and its shunt form the parallel combination $Z_c^{\rm eff}=R\,i\omega L_p/(R+i\omega L_p)$ of Eq.~(\ref{eq:tau}). Separating real and imaginary parts,
\begin{equation}
  Z_c^{\rm eff}=\frac{R\,(\omega L_p)^2}{R^2+(\omega L_p)^2}+i\,\frac{R^2\,\omega L_p}{R^2+(\omega L_p)^2}.
  \label{eq:Zceff}
\end{equation}
Only ${\rm Re}\,Z_c^{\rm eff}$ absorbs power, and it is this quantity that enters the numerator of Eq.~(\ref{eq:tau}). For $\omega L_p\ll R$, ${\rm Re}\,Z_c^{\rm eff}\simeq(\omega L_p)^2/R\ll R$ and ${\rm Im}\,Z_c^{\rm eff}\simeq\omega L_p$. Physically, almost all the loop current flows through the shunt. The voltage across the parallel pair, which is common to $R_c$ and $L_p$, is only $\simeq\omega L_p I$ instead of $RI$, so that the current through $R_c$ is a fraction $\sim\omega L_p/R$ of the loop current $I$, and the power dissipated in $R_c$, $|I_R|^2R\simeq(\omega L_p/R)^2|I|^2R$, is reduced by $(\omega L_p/R)^2$. For $\omega L_p\gg R$, instead, $Z_c^{\rm eff}\to R$ and the shunt becomes invisible. The shunt thus acts as a high-pass filter for the power delivered to the cold reservoir, with corner frequency $R/L_p$.

\subsection{OFF state}

In the OFF state $L_p=L_p^{\min}$, and Eq.~(\ref{eq:tau}) becomes
\begin{equation}
  \tau_{\rm off}(\omega)=\frac{4R\,{\rm Re}\,Z_c^{\rm eff}}{\left(R+{\rm Re}\,Z_c^{\rm eff}\right)^2+X_{\rm tot}^2},
  \label{eq:tauoffc}
\end{equation}
where $X_{\rm tot}=X_s+{\rm Im}\,Z_c^{\rm eff}-2/\omega C$ is the total loop reactance, including the small inductive contribution of the shunt. Two frequency ranges contribute to $G_{\rm off}$.

\textit{(i) The Foster resonance.} Foster's theorem cannot be applied directly to $X_{\rm tot}$, since $Z_c^{\rm eff}$ contains a resistor and ${\rm Im}\,Z_c^{\rm eff}$ decreases with frequency for $\omega L_p>R$. The zero of the loop reactance, however, survives: $X_{\rm tot}\to-\infty$ for $\omega\to0$ and $X_{\rm tot}\to+\infty$ for $\omega\to\omega_J^-$, so that $X_{\rm tot}$ vanishes at least once in between. At this frequency $\omega L_p^{\min}\ll R$, so that ${\rm Im}\,Z_c^{\rm eff}\simeq\omega L_p^{\min}$ and $X_{\rm tot}\simeq\omega(L_{\rm off}+L_p^{\min})-2/\omega C$, which vanishes at $\omega_0\simeq[(L_{\rm off}+L_p^{\min})C/2]^{-1/2}\simeq(L_{\rm off}C/2)^{-1/2}$. The shunt therefore does not remove the Foster resonance itself, i.e., the zero of the loop reactance. \chg{Instead, it suppresses its} thermal transmission, by mismatching the two dissipative loads at that frequency. The resonance is no longer matched: the two resistances seen by the loop are $R$ on the hot side and ${\rm Re}\,Z_c^{\rm eff}(\omega_0)\simeq(\omega_0L_p^{\min})^2/R$ on the cold side. Equation~(\ref{eq:tauoffc}) gives a peak transmission
\begin{equation}
  \tau_{\rm off}(\omega_0)\simeq\frac{4\,{\rm Re}\,Z_c^{\rm eff}(\omega_0)}{R}=4\left(\frac{\omega_0L_p^{\min}}{R}\right)^2\ll1 .
\end{equation}
For an underdamped resonance, $\omega_0\gg\Gamma_c$, treating the peak as a Lorentzian of half-width $\Gamma_c\simeq R/2L_{\rm off}=\Gamma/2$, set by the hot-side resistance alone, and using $\int\tau\,d\omega=\pi\Gamma_c\,\tau_{\rm off}(\omega_0)$, the integrated contribution of the resonance is
\begin{equation}
  G_{\rm res}\simeq\frac{k_B}{2}\,\Gamma_c\,\tau_{\rm off}(\omega_0)=\frac{k_BR}{L_{\rm off}}\left(\frac{\omega_0L_p^{\min}}{R}\right)^2 .
  \label{eq:Gres}
\end{equation}
Compared with the series-only leakage of Eq.~(\ref{eq:leak}), this is reduced by $2(\omega_0L_p^{\min}/R)^2$. In the overdamped case of Fig.~\ref{fig:spectra} \chg{(}$\omega_0/\Gamma\simeq0.22$\chg{,} with $\Gamma=R/L_{\rm off}$ as in Sec.~\ref{sec:foster}\chg{)}, there is no separate peak: the coupling capacitors only cut the transmission below $1/RC$, and the exact calculation shows that they change $G_{\rm off}$ by less than $2\,\%$.

\textit{(ii) The broadband background.} Away from the resonance, in the window
\begin{equation}
  \frac{2R}{L_{\rm off}}\ll\omega\ll\min\left(\frac{R}{L_p^{\min}},\,\omega_J\right),
  \label{eq:window}
\end{equation}
the series chain dominates the loop reactance, $X_{\rm tot}\simeq\omega L_{\rm off}\gg2R$, while the shunt is still an effective short, ${\rm Re}\,Z_c^{\rm eff}\simeq(\omega L_p)^2/R$. Equation~(\ref{eq:tauoffc}) then gives
\begin{equation}
  \tau_{\rm off}(\omega)\simeq\frac{4R\,(\omega L_p^{\min})^2/R}{(\omega L_{\rm off})^2}=4\left(\frac{L_p^{\min}}{L_{\rm off}}\right)^2 .
  \label{eq:plateau}
\end{equation}
The frequency dependence cancels: the series inductance reflects the photons with a power transmission $\propto(2R/\omega L_{\rm off})^2$, which decreases with frequency, while the shunt lets through a fraction $\propto(\omega L_p^{\min}/R)^2$, which increases with frequency. Their product is a flat plateau. For the parameters of Fig.~\ref{fig:spectra}, the window of Eq.~(\ref{eq:window}) extends from $2R/2\pi L_{\rm off}\simeq0.87\,$GHz up to the plasma frequency of the OFF-state chain, $\omega_J/2\pi\simeq15\,$GHz [Eq.~(\ref{eq:Xs}); $R/2\pi L_p^{\min}\simeq43\,$GHz is even higher], and covers most of the thermal spectrum around $100\,$mK. A numerical decomposition of $G_{\rm off}$ into the contributions of the frequency bands below, within and above this window shows that the plateau band carries $85$ and $91\,\%$ of $G_{\rm off}$ at $50$ and $100\,$mK, where the headline contrasts are quoted, while the high-frequency floor discussed below takes over above $\sim200\,$mK. With $L_{\rm off}=L_{\rm on}/d_s$, $G_{\rm off}/G_Q\simeq\tau_{\rm off}$ and
\begin{equation}
  \frac{G_{\rm off}}{G_Q}\simeq4d_s^2\left(\frac{L_p^{\min}}{L_{\rm on}}\right)^2,\qquad
  r\simeq\frac{\eta}{4d_s^2}\left(\frac{L_{\rm on}}{L_p^{\min}}\right)^2 .
  \label{eq:leakc}
\end{equation}
Compared with the Foster bound of Eq.~(\ref{eq:bound}), the contrast now scales as $d_s^{-2}$ instead of $d_s^{-1}$. Both powers come from the series chain. In the series-only switch the asymmetry enters linearly, through the width $R/L_{\rm off}$ of the transparent window. Once the shunt has suppressed the transmission of this window, the series chain acts instead as a reflector whose power transmission, $(2R/\omega L_{\rm off})^2$, is quadratic in $d_s$, as for any power ratio derived from an amplitude ratio. The shunt asymmetry $d_p$ does not enter $G_{\rm off}$ at all, since in the OFF state the shunt operates at its minimum inductance $L_p^{\min}$; it only sets the ON-state penalty discussed below. At fixed shunt, the contrast is therefore controlled by the series chain alone, whose junctions must be the most symmetric. Equations~(\ref{eq:plateau}) and (\ref{eq:leakc}) are asymptotic results: they require the window of Eq.~(\ref{eq:window}) to exist and to dominate the thermal integral, which depends on temperature, asymmetry and $C_J$. The $d_s^{-2}$ scaling is therefore not a universal bound; at high temperature it is cut off by the floor discussed in Sec.~\ref{sec:num} [Fig.~\ref{fig:rd}(a)].

\subsection{ON state and design window}

The price is paid in the ON state. The series chain is now transparent [$\omega L_{\rm on}\ll2R$], but the shunt sits at its maximum inductance $L_p^{\max}=L_p^{\min}/d_p$ and still short-circuits $R_c$ at the lowest frequencies, below $\omega_p=R/L_p^{\max}$. Neglecting the series inductance and the capacitors, Eq.~(\ref{eq:tau}) reduces to $\tau_{\rm on}=4R\,{\rm Re}\,Z_c^{\rm eff}/|R+Z_c^{\rm eff}|^2$. With $u=\omega/\omega_p=\omega L_p^{\max}/R$ and Eq.~(\ref{eq:Zceff}), a short calculation gives the remarkably simple result
\begin{equation}
  \tau_{\rm on}(\omega)=\frac{4u^2}{1+4u^2},\qquad 1-\tau_{\rm on}=\frac{1}{1+4u^2}\chg{.}
  \label{eq:tauonc}
\end{equation}
This is the transmission of a first-order high-pass filter: through the transparent series chain, $L_p^{\max}$ is shunted by $R_h\parallel R_c=R/2$, and photons are reflected below the corner frequency $\omega_p/2=R/2L_p^{\max}$, where $\tau_{\rm on}=1/2$. The loss of efficiency is $1-\eta=\frac{3}{\pi^2}\int_0^\infty dx\,K(x)\,[1-\tau_{\rm on}(x)]$, with $x=\hbar\omega/k_BT$. When $x_p=\hbar\omega_p/k_BT\ll1$, $K\simeq1$ wherever $1-\tau_{\rm on}$ is appreciable, and using $\int_0^\infty du/(1+4u^2)=\pi/4$,
\begin{equation}
  1-\eta\simeq\frac{3}{\pi^2}\,\frac{\pi}{4}\,x_p=\frac{3}{4\pi}\,\frac{\hbar R}{k_BT\,L_p^{\max}}=\frac{3}{4\pi}\,\frac{\hbar R\,d_p}{k_BT\,L_p^{\min}} .
  \label{eq:eta}
\end{equation}

Equations~(\ref{eq:leakc}) and (\ref{eq:eta}) define a design window for the shunt inductance. Let $\kappa_p=k_BTL_p^{\min}/\hbar R$ be the shunt analogue of the parameter $\alpha$ introduced in Sec.~\ref{sec:bound}. An effective OFF-state short across the thermal band requires $\omega L_p^{\min}\lesssim R$ up to $\omega\simeq5k_BT/\hbar$, i.e., $\kappa_p\lesssim0.2$. Small $\kappa_p$, however, increases the ON-state penalty, since Eq.~(\ref{eq:eta}) reads $1-\eta\simeq3d_p/(4\pi\kappa_p)$. A target efficiency $\eta$ thus requires $d_p\lesssim\frac{4\pi}{3}(1-\eta)\,\kappa_p$, and the two conditions are compatible only if
\begin{equation}
  d_p\lesssim\frac{4\pi}{3}(1-\eta)\times0.2\simeq0.8\,(1-\eta).
  \label{eq:dpwindow}
\end{equation}
For example, $\eta=0.95$ requires $d_p\lesssim4\,\%$. Equation~(\ref{eq:dpwindow}) is only a necessary condition; the optimal choice of $\kappa_p$ is derived in Sec.~\ref{sec:map}.

\subsection{Numerical results}\label{sec:num}

Figure~\ref{fig:spectra} shows the full numerical evaluation of Eq.~(\ref{eq:tau}) for a shunt chain identical to the series one ($L_p^{\min}=L_{\rm on}$, i.e., $\kappa_p=\alpha$). In the OFF state [Fig.~\ref{fig:spectra}(a)] the transmission develops the plateau $\tau\simeq4d^2=4\times10^{-4}$ predicted by Eq.~(\ref{eq:plateau}), and the transmission at the Foster frequency $\omega_0/2\pi\simeq0.1\,$GHz is reduced from $\tau=1$ to $\tau(\omega_0)\simeq2\times10^{-5}$, in exact agreement with $4(\omega_0L_p^{\min}/R)^2$. The contrast rises from $r=3.2$, $5.8$ and $15.5$ (series only) to $r=3.0\times10^3$, $3.5\times10^3$ and $880$ at $50$, $100$ and $300\,$mK. The ON-state efficiencies are $\eta=0.91$, $0.95$ and $0.95$, close to the values $0.90$, $0.95$ and $0.98$ given by Eq.~(\ref{eq:eta}). Figure~\ref{fig:rd}(a) shows that at $50\,$mK the contrast follows Eq.~(\ref{eq:leakc}) within $\simeq50\,\%$ for $d\lesssim4\,\%$, while the deviation reaches a factor of $2$ at $d=10\,\%$. The residual discrepancy arises because part of the thermal band lies below the lower edge of the window of Eq.~(\ref{eq:window}).

At $300\,$mK the contrast instead saturates at $\sim10^3$, independently of $d$ for $d\lesssim2\,\%$. This floor originates from the high-frequency tail of the thermal spectrum, where Eq.~(\ref{eq:window}) is violated in two ways. First, above the plasma frequency of the OFF-state chain, $\omega_J=\sqrt{N/L_{\rm off}C_J}$, the series chain becomes capacitive and its reactance decreases as $N/\omega C_J$. This produces the sharp antiresonance and the subsequent rise of $\tau_{\rm off}$ visible in Fig.~\ref{fig:spectra}(a): as long as the shunt is still a short, i.e., for $\omega_J\ll\omega\ll R/L_p^{\min}$, $\tau_{\rm off}\simeq4(\omega L_p^{\min})^2(\omega C_J/N)^2$ grows as $\omega^4$. Second, at even higher frequency $\omega L_p^{\min}$ approaches $R$ and the shunt ceases to be a short. Separating the two mechanisms numerically, we find that at $300\,$mK the finite plasma frequency of the series chain triples $G_{\rm off}$, the capacitance of the shunt junctions adds $7\,\%$, and a stray capacitance of $2\,$fF across the series chain multiplies it by a further factor of $5$. The high-frequency leakage floor can be lowered by reducing $L_p^{\min}$ and by pushing the plasma frequency of the junctions upward. At fixed $L_{\rm on}$, the latter is set by the ratio between the critical-current density and the specific capacitance of the junctions, and not by the length of the chain, since $C_J/N$ does not depend on $N$ (Sec.~\ref{sec:chain}). The value $C_J=10\,$fF assumed here corresponds to a plasma frequency of $\simeq150\,$GHz per junction in the ON state. For Al/AlO$_x$ junctions with a specific capacitance of $\simeq60\,$fF/$\mu$m$^2$, this requires a critical-current density of $\simeq2\,$kA/cm$^2$. A lower one would bring $\omega_J$ of the OFF-state chain closer to the thermal band and raise the floor accordingly.

\subsection{Design map}\label{sec:map}

\begin{figure}[!t]
  \centering
  \includegraphics[width=\columnwidth]{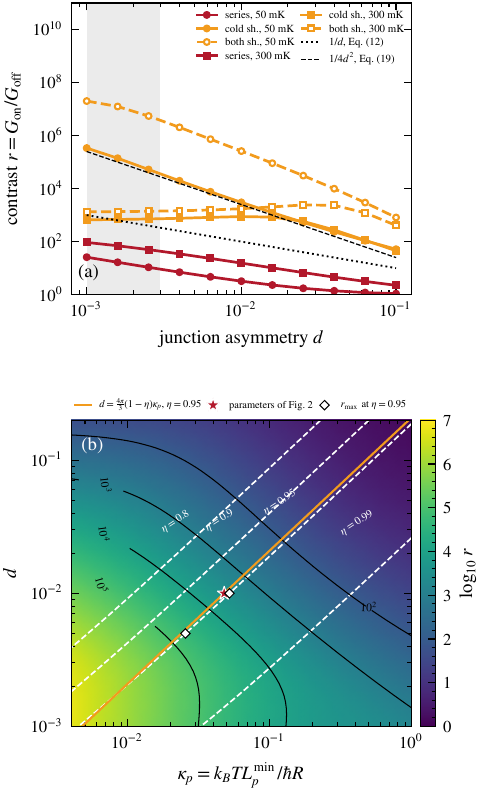}
  \caption{(a) Intrinsic contrast $r$ versus junction asymmetry $d$ for the series-only switch (red), and for the complementary switch with a cold-side shunt (orange solid) or shunts on both reservoirs (orange dashed, open symbols; Appendix~\ref{sec:hot}), at $50\,$mK (circles) and $300\,$mK (squares). The dotted black line is the upper limit $1/d$ of Eq.~(\ref{eq:bound}), and the dashed black line is Eq.~(\ref{eq:leakc}) with $\eta=1$ and $L_p^{\min}=L_{\rm on}$, i.e., $1/4d^2$. The shaded region, $d<0.3\,\%$, marks where the OFF-state phase fluctuations of the $N=5$ chain exceed $\langle\delta\varphi^2\rangle=0.1$ at $100\,$mK, so that the linear description is an extrapolation (Appendix~\ref{app:lin}). (b) Design map of the complementary switch at $T=100\,$mK. Color: contrast $r$ versus the shunt parameter $\kappa_p=k_BTL_p^{\min}/\hbar R$ and the junction asymmetry $d_s=d_p=d$ of the two chains; black lines mark $r=10^2$, $10^3$, $10^4$ and $10^5$. White dashed lines are contours of constant ON-state efficiency $\eta$. The orange line is the analytic boundary $d_p=\frac{4\pi}{3}(1-\eta)\kappa_p$ for $\eta=0.95$, along which Eq.~(\ref{eq:rmax}) gives the largest contrast. Diamonds mark the numerical $r_{\max}$ at $\eta=0.95$ for $d=1\,\%$ and $0.5\,\%$ (Sec.~\ref{sec:map}). The star marks the parameters of Fig.~\ref{fig:spectra}, whose series chain is used throughout panel (b).}
  \label{fig:rd}
\end{figure}

Figure~\ref{fig:rd}(b) summarizes the trade-off between contrast and efficiency over the whole parameter space of the shunt. We keep the series chain of Fig.~\ref{fig:spectra} ($N=5$, $I_{c0}=3\,\mu$A, i.e., $\alpha=0.048$ at $100\,$mK), vary $L_p^{\min}$ through the critical current of the shunt SQUIDs at fixed critical-current density, and assign the same asymmetry to both chains, $d_s=d_p=d$. The numerical contours of constant $\eta$ follow the analytic boundary $d_p=\frac{4\pi}{3}(1-\eta)\,\kappa_p$ derived above. For $\eta=0.95$ the two curves are indistinguishable over more than two decades of $\kappa_p$. At fixed $d$, a larger $\kappa_p$ improves the ON state but lowers the contrast as $\kappa_p^{-2}$, since $L_p^{\min}/L_{\rm on}=\kappa_p/\alpha$ in Eq.~(\ref{eq:leakc}). The best contrast compatible with a target efficiency therefore lies on the boundary itself. Substituting $\kappa_p=3d_p/[4\pi(1-\eta)]$ into Eq.~(\ref{eq:leakc}) gives
\begin{equation}
  r_{\max}\simeq\frac{\eta}{36}\,\frac{[4\pi(1-\eta)\,\alpha]^2}{d_s^2\,d_p^2} .
  \label{eq:rmax}
\end{equation}
Equation~(\ref{eq:rmax}) gives the optimum of the asymptotic model; the optimum of the full circuit is found numerically. For $\eta=0.95$ and $d=1\,\%$, Eq.~(\ref{eq:rmax}) yields $r_{\max}\simeq2.4\times10^3$, while the full calculation, in which $\kappa_p$ is chosen so that $\eta=0.95$ exactly, gives $3.0\times10^3$. Equation~(\ref{eq:rmax}) is conservative because Eq.~(\ref{eq:leakc}) overestimates the OFF-state leakage by $\sim50\,\%$, since part of the thermal band lies below the lower edge of the window of Eq.~(\ref{eq:window}). This more than compensates \chg{for} the slightly larger ON-state loss of the full calculation, in which the series chain and the coupling capacitors reduce $\eta$ by a further $\simeq0.4\,\%$ with respect to Eq.~(\ref{eq:eta}). Remarkably, at fixed efficiency and in an intermediate range of asymmetries the optimal contrast scales as $d_s^{-2}d_p^{-2}$, i.e., as $d^{-4}$ for identical chains, much faster than the $d_s^{-2}$ dependence of Eq.~(\ref{eq:leakc}) at fixed shunt. Only at fixed efficiency does the shunt asymmetry affect the contrast, because a smaller $d_p$ allows a smaller $L_p^{\min}$ for the same ON-state penalty. Halving the asymmetry to $0.5\,\%$ indeed raises the numerical $r_{\max}$ to $5.0\times10^4$, i.e., by a factor of $17$, close to $2^4=16$. The $d^{-4}$ dependence is an intermediate-regime scaling law rather than an asymptotic behavior for $d\to0$. Reducing $d_s$ lowers the plasma frequency of the OFF-state series chain to $\sqrt{d_s}\,\omega_J^{\rm on}$, where $\omega_J^{\rm on}$ is its ON-state value, so that the plateau covers the thermal band only for $d_s\gg(k_BT/\hbar\omega_J^{\rm on})^2$, i.e., $d_s\gg2\times10^{-4}$ at $100\,$mK for the chain of Fig.~\ref{fig:spectra}. For smaller $d_s$ the high-frequency floor rises. Reducing $d_p$, in turn, requires $L_p^{\min}\propto d_p$, i.e., shunt SQUIDs whose critical currents, and hence junction areas, grow as $1/d_p$. Equation~(\ref{eq:rmax}) also shows that $r_{\max}$ grows as $\alpha^2$, i.e., with the ON-state inductance of the series chain, until the series cutoff of the ON state (Appendix~\ref{app:eta}) starts to reduce $\eta$. The parameters of Fig.~\ref{fig:spectra} [star in Fig.~\ref{fig:rd}(b)] lie close to the optimal boundary for $\eta=0.95$: with $\kappa_p=\alpha=0.048$, slightly below the optimum $\kappa_p\simeq0.052$, they give $r=3.5\times10^3$ at $\eta=0.946$.

\section{Implementation on I\lowercase{n}A\lowercase{s}OI}\label{sec:inasoi}

\subsection{Platform and reservoir model}

InAs-on-insulator (InAsOI) consists of a $100$-nm-thick InAs epilayer grown on a step-graded In$_x$Al$_{1-x}$As metamorphic buffer on semi-insulating GaAs; the buffer becomes insulating at cryogenic temperatures and electrically isolates neighboring devices~\cite{Paghi2025,PaghiAFM2025}. Here it is used only for the resistive reservoirs, whose electron--phonon coupling is about two orders of magnitude weaker than in metals~\cite{Battisti2024}.

We model each reservoir as an InAs mesa of volume $V=2\times6\times0.1\,\mu$m$^3$. With a sheet resistance $R_\square\simeq50\,\Omega$ the mesa comprises three squares, giving $R\simeq150\,\Omega$, the value used throughout.
 The electrons of each reservoir exchange heat with the phonon bath at temperature $T_b$ through
\begin{equation}
  P_{\rm ep}(T)=\Sigma V\left(T^{\beta}-T_b^{\beta}\right),\qquad G_{\rm ep}=\frac{dP_{\rm ep}}{dT}=\beta\Sigma VT^{\beta-1},
  \label{eq:Pep}
\end{equation}
where $\Sigma$ is the electron--phonon coupling constant. For InAsOI, $\Sigma=(3.0$--$4.2)\times10^{7}\,$W\,m$^{-3}$K$^{-\beta}$ has been measured in two devices between $100$ and $220\,$mK~\cite{Battisti2024}; we use $\Sigma=3.6\times10^{7}\,$W\,m$^{-3}$K$^{-\beta}$ and $\beta\simeq5.8$~\cite{Battisti2024}. Above $220\,$mK, where both parameters were observed to decrease~\cite{Battisti2024}, our results rely on an extrapolation; recent Josephson thermometry on InAsOI junctions provides an independent determination of $\Sigma$ and $\beta$~\cite{DeSimoni2026}. The same $100$-nm-thick epilayer has an electron density $n\simeq2.5\times10^{18}\,$cm$^{-3}$~\cite{Battisti2024}.
For comparison, $\Sigma\simeq2\times10^9\,$W\,m$^{-3}$K$^{-5}$ for Cu~\cite{Battisti2024,Giazotto2006}.

\subsection{Crossover temperature}

The photonic channel matters only if it competes with electron--phonon relaxation. We define the crossover temperature $T^*$ by $G_Q(T^*)=G_{\rm ep}(T^*)$, i.e., the temperature at which a perfectly transmitting photonic channel and the electron--phonon coupling of one reservoir have equal thermal conductances. Using $G_Q=\pi^2k_B^2T/3h$ and Eq.~(\ref{eq:Pep}),
\begin{equation}
  \frac{\pi^2k_B^2}{3h}\,T^*=\beta\Sigma V\,T^{*\,\beta-1}
  \quad\Longrightarrow\quad
  T^*=\left(\frac{\pi^2k_B^2}{3h\,\beta\Sigma V}\right)^{1/(\beta-2)} .
  \label{eq:Tstar}
\end{equation}
For our reservoir, $T^*\simeq230\,$mK. Since $T^*\propto V^{-1/(\beta-2)}\simeq V^{-0.26}$, a ten times larger volume lowers it to $\simeq125\,$mK. For a Cu reservoir of the same volume ($\beta=5$), Eq.~(\ref{eq:Tstar}) gives $T^*\simeq43\,$mK. Below $T^*$ the photonic channel dominates the thermal budget of the reservoir, so that switching it ON and OFF has a large effect on the reservoir temperature. Above $T^*$ the electron--phonon coupling, which grows as $T^{\beta-1}$, takes over and masks the switching.

\subsection{Devices}\label{sec:devices}

We compare the series-only and complementary (cold-side shunt) versions of the SQUID switch of Secs.~\ref{sec:foster} and \ref{sec:compl}. We assume Al/AlO$_x$ tunnel junctions fabricated on the InAsOI chip, so that the InAs epilayer is used only for the reservoirs. Tunnel junctions are free of quasiparticle dissipation over the thermal band (Appendix~\ref{app:gap}).

\subsection{Thermal response}

\begin{figure}[!t]
  \centering
  \includegraphics[width=\columnwidth]{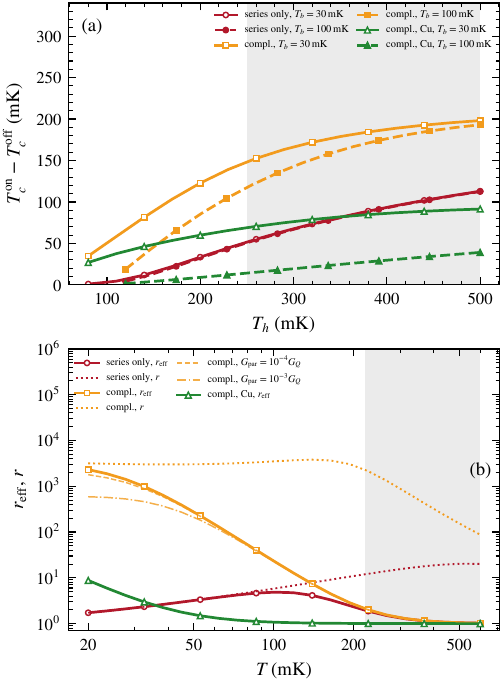}
  \caption{InAsOI implementation. (a) Temperature modulation $\Delta T_c=T_c^{\rm on}-T_c^{\rm off}$ of the cold reservoir versus $T_h$ for series-only (red) and complementary, cold-side-shunt (orange) SQUID switches with Al/AlO$_x$ tunnel junctions, at the bath temperatures $T_b=30\,$mK (solid) and $100\,$mK (dashed). Parameters are given in the text; the SQUID curves hold for $N=5$ and $N=10$ chains alike (Sec.~\ref{sec:chain}). The shaded areas mark where $\Sigma$ and $\beta$ are extrapolated: $T_h\gtrsim250\,$mK in (a), where $T_c^{\rm on}$ exceeds $220\,$mK, and $T>220\,$mK in (b). Symbols distinguish the devices. (b) Relaxation-rate contrast $r_{\rm eff}(T)$ of Eq.~(\ref{eq:reff}), linearized at the temperature $T$ on the horizontal axis and including electron--phonon relaxation in the cold reservoir (solid lines with symbols), intrinsic contrast $r$ (dotted), and $r_{\rm eff}$ of the complementary switch with an additional parasitic conductance $G_{\rm par}=10^{-4}\,G_Q$ (dashed) and $10^{-3}\,G_Q$ (dash-dotted). Green curves with triangles show the complementary switch with Cu reservoirs of the same volume and resistance. In (a), above $T_h\simeq290\,$mK even the $N=10$ chain falls below $\Delta U/k_BT_h=10$ (Sec.~\ref{sec:chain}).}
  \label{fig:inasoi}
\end{figure}

To obtain observable quantities, we assume that the hot reservoir is held at a fixed $T_h$, e.g., by Joule heating, and compute the steady-state temperature of the cold reservoir from the heat balance
\begin{equation}
  P_\gamma(T_h,T_c)=P_{\rm ep}(T_c),
  \label{eq:balance}
\end{equation}
with $P_\gamma$ from Eq.~(\ref{eq:P}) evaluated in the ON or OFF state and $T_b=30\,$mK. Any parasitic load on the cold reservoir would enter the right-hand side of Eq.~(\ref{eq:balance}). Figure~\ref{fig:inasoi}(a) shows the resulting temperature modulation $\Delta T_c=T_c^{\rm on}-T_c^{\rm off}$. At $T_h=300\,$mK the complementary SQUID switch gives $\simeq166\,$mK, and the series-only switch only $\simeq68\,$mK. At a higher bath temperature, $T_b=100\,$mK (dashed lines), the modulation of the complementary switch decreases to $\simeq143\,$mK, because the OFF-state temperature of the cold reservoir cannot fall below $\simeq104\,$mK, whereas that of the series-only switch is unchanged ($\simeq67\,$mK). These values neglect external heat loads and are therefore upper bounds. The corresponding nonlinear power ratio of the complementary switch is $r_P(300\,{\rm mK},81\,{\rm mK})\simeq1.9\times10^3$. Parasitic loads matter, because at the operating point the OFF-state photonic power of the complementary switch is only $\simeq20\,$aW. Solving Eq.~(\ref{eq:balance}) with an additional load $P_0$ on the cold reservoir, the modulation of the complementary SQUID switch decreases from $166\,$mK to $137$, $90$ and $61\,$mK for $P_0=0.1$, $1$ and $3\,$fW, whereas that of the series-only switch decreases only from $68$ to $46\,$mK at $3\,$fW. A load of a few fW, as observed in Ref.~\cite{Battisti2025}, would therefore remove most of the advantage of the complementary design, which requires parasitic loads well below $0.1\,$fW. \chg{The predicted modulations} should be compared with the $\simeq45\,$mK measured in the first InAsOI device, which had a different geometry and an additional heat load of a few fW of unidentified origin~\cite{Battisti2025}.

Figure~\ref{fig:inasoi}(b) shows the relaxation-rate contrast $r_{\rm eff}(T)$ of Eq.~(\ref{eq:reff}) with $G_{\rm par}=0$; the dotted lines show the intrinsic contrast $r$, and the thin lines the effect of a parasitic conductance $G_{\rm par}=10^{-4}$ and $10^{-3}\,G_Q$ on the complementary switch. Three regimes can be identified. (i) When $G_{\rm ep}+G_{\rm par}\ll G_{\rm off}$, $r_{\rm eff}\to r$ and the relaxation-rate contrast reflects the intrinsic contrast. Since $G_{\rm ep}\propto T^{\beta-1}$, this requires $T\ll T^*r^{-1/(\beta-2)}$, i.e., $T\lesssim30\,$mK for $r\simeq3\times10^3$. The complementary SQUID switch approaches this regime at $20\,$mK, where $r_{\rm eff}\simeq2.3\times10^3$ and $r\simeq3.2\times10^3$. A parasitic conductance of the cold reservoir to the bath, e.g., through thermometer or heater leads or control lines, acts in the same way: $G_{\rm par}=10^{-4}$ ($10^{-3}$)\,$G_Q$ lowers $r_{\rm eff}$ of the complementary SQUID switch from $2.3\times10^3$ to $1.8\times10^3$ ($590$) at $20\,$mK, and leaves it at $270$ (lowers it to $210$) at $50\,$mK, while above $\sim100\,$mK it is negligible compared with $G_{\rm ep}$. (ii) When $G_{\rm off}\ll G_{\rm ep}\ll G_{\rm on}$, the OFF state is limited by the electron--phonon coupling, and $r_{\rm eff}\simeq G_{\rm on}/G_{\rm ep}=\eta\,(T^*/T)^{\beta-2}$ irrespective of $r$. The complementary SQUID switch enters this regime already at $50\,$mK, where $r_{\rm eff}\simeq3\times10^2$ is set by $G_{\rm ep}$, whereas $r\simeq3.0\times10^3$. (iii) For $T\gg T^*$, $G_{\rm ep}\gg G_{\rm on}$ and $r_{\rm eff}\to1+(G_{\rm on}-G_{\rm off})/G_{\rm ep}\to1$, irrespective of $r$: all designs converge. For the same reason, the optional hot-side shunt of Appendix~\ref{sec:hot} leaves $r_{\rm eff}$ virtually unchanged above $\sim50\,$mK. \emph{The figure of merit of a photonic switch that can actually be observed is therefore set jointly by the switch contrast and by $T^*$.} This favors reservoirs with small volume and weak electron--phonon coupling, such as InAsOI.

The advantage of the semiconductor platform appears when the same complementary switch is \chg{equipped with} Cu reservoirs of identical volume and resistance. The photonic circuit, and thus $G_{\rm on}$ and $G_{\rm off}$, are unchanged, but for Cu ($\Sigma\simeq2\times10^9\,$W\,m$^{-3}$K$^{-5}$, $\beta=5$~\cite{Giazotto2006}) $T^*\simeq43\,$mK. At $T_h=300\,$mK the modulation decreases from $166$ to $76\,$mK at $T_b=30\,$mK, and from $143$ to $19\,$mK at $T_b=100\,$mK [green curves in Fig.~\ref{fig:inasoi}(a)], and $r_{\rm eff}$ drops from $\simeq270$ to $\simeq1.6$ at $50\,$mK and from $\simeq23$ to $\simeq1.07$ at $100\,$mK [Fig.~\ref{fig:inasoi}(b)]. Moreover, a Cu reservoir of this volume reaches $R=150\,\Omega$ only as a meander about $0.1\,$mm long, since $R=\rho\ell^2/V$ with $\rho\simeq2$--$4\,\mu\Omega\,$cm~\cite{Pierre2003}, whereas the InAs mesa provides it with three squares.

Finally, stray capacitances and flux-bias lines add parasitic channels. A stray capacitance of $2\,$fF across the series chain, comparable to $C_J/N$, leaves $r$ practically unchanged below $100\,$mK but reduces it from $880$ to $190$ at $300\,$mK, which favors compact chains. The flux lines, in turn, must be filtered so that they do not deliver heat to the cold reservoir at the aW level.

\subsection{Switching dynamics}\label{sec:dyn}

The relaxation time introduced in Sec.~\ref{sec:model} is set by the thermal relaxation of the cold reservoir. Its electronic temperature obeys
\begin{equation}
  C_e(T_c)\,\frac{dT_c}{dt}=P_\gamma(T_h,T_c)-P_{\rm ep}(T_c),
  \label{eq:dyn}
\end{equation}
where $C_e$ is the electronic heat capacity of the cold reservoir. Here we assume that, when the fluxes are changed, the transmission $\tau(\omega)$ takes its new value instantaneously, so that $P_\gamma$ follows the switch without delay. This holds as long as the electrical response of the loop is faster than the thermal response of the reservoir. The photons that carry the heat have frequencies of order $k_BT/h\sim1\,$GHz, and their transmission adjusts within the electrical relaxation time of the loop, which is at most $L_{\rm off}/2R\simeq0.2\,$ns. Only photons below $1/2\pi RC\simeq11\,$MHz respond on the slower time scale $RC\simeq15\,$ns set by the coupling capacitors, but they carry less than $1\,\%$ of the thermal power. Both times are short compared with the thermal times derived below, which start at $\simeq125\,$ns. The flux pulses are assumed to be equally fast. The times computed below are thus intrinsic thermal response times following an ideal switching of the circuit, not necessarily the overall switching times of an experimental device, which also depend on the flux drive. The electronic heat capacity of a degenerate electron gas is $C_e=\gamma VT$, with Sommerfeld coefficient $\gamma=(\pi^2/3)k_B^2\nu_F$~\cite{Giazotto2006}. Here $\nu_F=m_{\rm F}k_F/\pi^2\hbar^2$ is the density of states at the Fermi level (both spin directions), $k_F=(3\pi^2n)^{1/3}$ the Fermi wave vector, $n$ the electron density and $m_{\rm F}$ the density-of-states effective mass at the Fermi level. For the measured density of the epilayer, $n\simeq2.5\times10^{18}\,$cm$^{-3}$~\cite{Battisti2024}, a parabolic band with the band-edge mass of InAs, $m^*=0.023\,m_e$~\cite{Cardona1961}, would give a Fermi energy of $\simeq0.29\,$eV, comparable with the band gap $E_g\simeq0.42\,$eV~\cite{Vurgaftman2001}. The conduction band is then nonparabolic, and the effective mass increases with the carrier concentration~\cite{Cardona1961}. We describe this with the Kane dispersion $E(1+E/E_g)=\hbar^2k^2/2m^*$~\cite{Kane1957}, which gives $E_F\simeq0.20\,$eV and $m_{\rm F}=m^*(1+2E_F/E_g)\simeq0.045\,m_e$, about twice the band-edge value. We obtain $\gamma\simeq0.098\,$J\,m$^{-3}$K$^{-2}$, about three orders of magnitude smaller than in metals, and $C_e\simeq1.2\times10^{-20}\,$J/K at $100\,$mK for our reservoir. A more accurate value requires a realistic band model of the epilayer or a measurement of the effective mass at this density. All thermal times below scale linearly with $\gamma$, whereas the steady states, the contrasts and $\Delta T_c$ do not depend on it.

\begin{figure}[!t]
  \centering
  \includegraphics[width=\columnwidth]{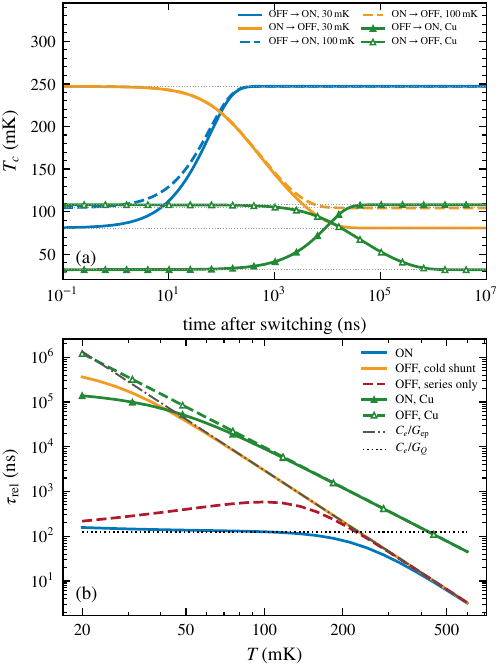}
  \caption{Switching dynamics of the complementary SQUID switch on InAsOI. (a) Cold-reservoir temperature after switching from OFF to ON (blue) and from ON to OFF (orange), from Eq.~(\ref{eq:dyn}) with $T_h=300\,$mK, for $T_b=30\,$mK (solid) and $100\,$mK (dashed). Green curves with triangles show the same transitions with Cu reservoirs of the same volume at $T_b=30\,$mK. Dotted lines mark the steady states. (b) Linear relaxation time $\tau_{\rm rel}=C_e/(G_\gamma+G_{\rm ep})$ in the ON (blue) and OFF (orange) states, and in the OFF state of the series-only switch (red dashed). Green curves with triangles show the ON (solid) and OFF (dashed) states of the complementary switch with Cu reservoirs of the same volume. The dash-dotted and dotted lines are the electron--phonon time $C_e/G_{\rm ep}$ and the photonic time $t_Q=C_e/G_Q$ of Eq.~(\ref{eq:tQ}) for InAsOI. The heat capacity is computed from the Sommerfeld coefficient of Sec.~\ref{sec:dyn} with $n=2.5\times10^{18}\,$cm$^{-3}$ and the Kane mass $m_{\rm F}\simeq0.045\,m_e$.}
  \label{fig:dyn}
\end{figure}

For small deviations $\delta T=T_c-\bar T_c$ from the steady state $\bar T_c$, defined by $P_\gamma(T_h,\bar T_c)=P_{\rm ep}(\bar T_c)$, Eq.~(\ref{eq:dyn}) can be linearized. Since $\tau(\omega)$ does not depend on temperature, $T_c$ enters $P_\gamma$ only through $n_c(\omega)$ in Eq.~(\ref{eq:P}), so that $-\partial P_\gamma/\partial T_c=G_\gamma(\bar T_c)$, whereas $\partial P_{\rm ep}/\partial T_c=G_{\rm ep}(\bar T_c)$. Hence $C_e\,d\delta T/dt=-(G_\gamma+G_{\rm ep})\,\delta T$, and the deviation decays exponentially with the relaxation time
\begin{equation}
  \tau_{\rm rel}=\frac{C_e}{G_\gamma+G_{\rm ep}},
  \label{eq:tsw}
\end{equation}
where all quantities are evaluated at $\bar T_c$. The photonic and electron--phonon channels act in parallel. Since both $C_e$ and $G_Q$ are proportional to $T$, a perfectly transmitting channel relaxes the reservoir in a temperature-independent time,
\begin{equation}
  t_Q=\frac{C_e}{G_Q}=\frac{3h\,\gamma V}{\pi^2k_B^2}\simeq125\,{\rm ns}.
  \label{eq:tQ}
\end{equation}
Figure~\ref{fig:dyn}(a) shows the full nonlinear evolution obtained from Eq.~(\ref{eq:dyn}) for the complementary SQUID switch with $T_h=300\,$mK, at the bath temperatures $T_b=30$ and $100\,$mK. For $T_b=30\,$mK, after switching ON, $T_c$ rises from $81$ to $247\,$mK and reaches $90\,\%$ of the swing within $t_{90}\simeq130\,$ns. After switching OFF, the same fraction of the return swing takes $t_{90}\simeq5.7\,\mu$s, about $43$ times longer. For $T_b=100\,$mK the OFF state settles at $104\,$mK, the ON transition is unchanged, and the return swing, which is smaller and ends at a temperature where the electron--phonon coupling is stronger, takes $2.9\,\mu$s. The asymmetry has a simple origin: ON transitions proceed through the photonic channel, $G_{\rm on}\simeq\eta G_Q$, in a time of order $t_Q$, whereas OFF transitions are limited by the much weaker electron--phonon coupling of the cold reservoir. Full temperature swings are thus compatible with repetition rates up to $\sim170\,$kHz at $T_b=30\,$mK and $\sim300\,$kHz at $T_b=100\,$mK. Time scales of this order are accessible to radio-frequency electron thermometry~\cite{Gasparinetti2015,Karimi2020}. Faster operation requires an active reset of the OFF state, for instance by connecting the cold reservoir to a second photonic channel \chg{toward} the bath, or by electronic refrigeration with tunnel junctions~\cite{Giazotto2006}.

\textit{Validity of the thermal description.} Equation~(\ref{eq:dyn}) assumes that the electrons of the reservoir are described at any time by a Fermi--Dirac distribution with temperature $T_c(t)$. This requires that diffusion across the reservoir and electron--electron relaxation be faster than $\tau_{\rm rel}$. With $R_\square\simeq50\,\Omega$ and the density of states given above, the Einstein relation yields a diffusion constant $D\simeq0.05\,$m$^2$/s, so that the diffusion time over the $6\,\mu$m long mesa is $\ell^2/D\simeq0.7\,$ns. Since the thermal length $\sqrt{\hbar D/k_BT}\simeq2\,\mu$m at $100\,$mK exceeds the thickness of the epilayer, electron--electron scattering is quasi-two-dimensional, with rate $1/\tau_{ee}\simeq(k_BT/\hbar)(e^2R_\square/2\pi\hbar)\ln(\pi\hbar/e^2R_\square)$~\cite{Giazotto2006}, i.e., $\tau_{ee}\simeq7\,$ns at $100\,$mK and $\simeq9\,$ns at $81\,$mK. Both times are at least one order of magnitude shorter than the shortest relaxation time, $\simeq125\,$ns, although $\tau_{ee}$ is only an order-of-magnitude estimate that has not been measured in InAsOI. The small heat capacity also implies sizable thermodynamic fluctuations of the electronic temperature, $\langle\delta T^2\rangle=k_BT^2/C_e$~\cite{Karimi2020}, i.e., $\sqrt{\langle\delta T^2\rangle}\simeq3\,$mK at $81$ and $100\,$mK and $\simeq5\,$mK at $247\,$mK. These fluctuations are small compared with $\Delta T_c\simeq166\,$mK, but are not negligible when small temperature changes are measured, e.g., in the presence of parasitic loads or when the OFF state is characterized. They have a correlation time of order $\tau_{\rm rel}$ and are averaged out over measurement times much longer than $\tau_{\rm rel}$.

Figure~\ref{fig:dyn}(b) quantifies this picture through the linearized time $\tau_{\rm rel}$ of Eq.~(\ref{eq:tsw}) over a wide temperature range. In the ON state, $G_\gamma=G_{\rm on}=\eta G_Q$, and below $T^*$ the photonic term dominates, $G_{\rm on}\gg G_{\rm ep}$. Hence
\begin{equation}
  \tau_{\rm rel}^{\rm on}\simeq\frac{C_e}{\eta G_Q}=\frac{t_Q}{\eta}.
\end{equation}
Since $\eta$ depends only weakly on temperature, $\tau_{\rm rel}^{\rm on}$ inherits the temperature independence of $t_Q$ and, with $\eta\simeq0.91$--$0.95$, lies at $\simeq125$--$135\,$ns between $50$ and $100\,$mK. Below $50\,$mK it grows to $\simeq160\,$ns at $20\,$mK, because the ON-state efficiency drops to $\eta\simeq0.79$ [Fig.~\ref{fig:spectra}(b)]: the corner frequency of the shunt, $R/2L_p^{\max}$, approaches the thermal frequency ($x_p\simeq1$ at $20\,$mK). Above $T^*$ the electron--phonon conductance becomes comparable with $G_{\rm on}$ and shortens $\tau_{\rm rel}^{\rm on}$ further. In the OFF state, instead, $G_{\rm off}\ll G_{\rm ep}$ and the reservoir relaxes through the electron--phonon coupling alone, $\tau_{\rm rel}^{\rm off}\simeq C_e/G_{\rm ep}=\gamma T^{2-\beta}/\beta\Sigma$. This time decreases steeply with temperature, from $6.4\,\mu$s at $81\,$mK, the OFF steady state at $T_b=30\,$mK, to $1.6\,\mu$s at $120\,$mK and $0.31\,\mu$s at $180\,$mK. \chg{When the two linearized times are compared} at the same temperature, and hence with the same heat capacity $C_e(T)$, the heat capacity cancels,
\begin{equation}
  \frac{\tau_{\rm rel}^{\rm off}}{\tau_{\rm rel}^{\rm on}}=\frac{C_e/(G_{\rm off}+G_{\rm ep})}{C_e/(G_{\rm on}+G_{\rm ep})}=\frac{G_{\rm on}+G_{\rm ep}}{G_{\rm off}+G_{\rm ep}}=r_{\rm eff},
  \label{eq:ratio}
\end{equation}
which is the relaxation-rate contrast of Eq.~(\ref{eq:reff}) with $G_{\rm par}=0$. This identity holds only for this comparison: $r_{\rm eff}(T)$ is the ratio of the linear relaxation rates of the cold reservoir at one temperature and with one heat capacity. In linear response, contrast and speed are therefore closely linked: the better the switch isolates the cold reservoir in the OFF state, the longer the reservoir takes to relax once the channel is closed. The ON and OFF transitions of Fig.~\ref{fig:dyn}(a), instead, take place between different temperatures and heat capacities. The ratio of their durations ($\simeq43$ for $T_b=30\,$mK) is thus neither $r_{\rm eff}$ at any single temperature nor $r_P$, and the nonlinear switching is described by $\Delta T_c$, $r_P$ and the two times $t_{90}$ together. For comparison, the series-only switch, whose OFF state still leaks through the Foster window, relaxes in $0.2$--$0.6\,\mu$s, at the price of a much smaller contrast.

The small heat capacity of the InAs electron gas is equally important. For Cu, $\gamma\simeq97\,$J\,m$^{-3}$K$^{-2}$~\cite{Martin1973}, about $10^3$ times larger, so that $t_Q\simeq0.12\,$ms for the same volume, and the ON and OFF transitions take $\simeq20\,\mu$s and $\simeq0.3\,$ms, about $150$ and $50$ times longer than with InAsOI, with a swing from $32$ to only $108\,$mK [green curves in Fig.~\ref{fig:dyn}]. A smaller metallic reservoir recovers part of the thermal advantage: since $T^*\propto V^{-1/3}$ for Cu [Eq.~(\ref{eq:Tstar})], a volume of $\simeq0.008\,\mu$m$^3$ raises $T^*$ to $230\,$mK and yields $r_{\rm eff}\simeq90$ and $12$ at $50$ and $100\,$mK, within a factor of $3$ of InAsOI. Such a wire, $\simeq6\,\mu$m long with a cross section of $\simeq25\times50\,$nm$^2$, would still be $\simeq6$ times slower, $t_Q\simeq0.8\,\mu$s. At equal $T^*$, the advantages of InAsOI thus reduce to speed and to the possibility of obtaining $R$ in a few squares of a compact mesa.

\begin{table*}[!t]
\caption{Summary of the designs discussed in this work. $r$ is the intrinsic contrast $r_G$, linearized at $T=50$, $100$ and $300\,$mK, $\eta$ the ON-state efficiency at $100\,$mK, and $\Delta T_c=T_c^{\rm on}-T_c^{\rm off}$ the modulation of the InAsOI cold reservoir at $T_h=300\,$mK and $T_b=30\,$mK. SQUID chains have $L_{\rm on}=0.55\,$nH and $C_J/N=2\,$fF. For the $d=1\,\%$ designs the ON-state relaxation time is $\tau_{\rm rel}^{\rm on}\simeq{}t_Q/\eta\simeq125$--$135\,$ns ($\simeq200\,$ns for the conservative complementary design).}
\label{tab:summary}
\begin{ruledtabular}
\begin{tabular}{lccccccl}
Design & $r$(50\,mK) & $r$(100\,mK) & $r$(300\,mK) & $\eta$ & $\Delta T_c$ (mK) & Controls & Limitation / requirement \\
\hline
SQUID, series only, $d=1\,\%$ & $3.2$ & $5.8$ & $16$ & $0.99$ & $68$ & 1 flux & Foster bound, $r\leq1/d$ \\
SQUID, complementary, $d=1\,\%$ & $3.0\times10^3$ & $3.5\times10^3$ & $880$ & $0.95$ & $166$ & 1 flux$^{\rm a}$ & $d_{\rm eff}=d-\beta_L/4>0$ \\
\hline
Conservative$^{\rm b}$, series only & $1.1$ & $1.3$ & $2.3$ & $0.99$ & $18$ & 1 flux & -- \\
Conservative$^{\rm b}$, complementary & $52$ & $43$ & $45$ & $0.61$ & $74$ & 1 flux$^{\rm a}$ & -- \\
\end{tabular}
\end{ruledtabular}
\par\vspace{3pt}\raggedright\footnotesize $^{\rm a}$With a static offset $\Phi_p=\Phi_s+\Phi_0/2$ (Sec.~\ref{sec:chain}).\\
$^{\rm b}$Al/AlO$_x$ SQUIDs with a large junction asymmetry $d_s=d_p=0.1$ and a parasitic load $P_0=1\,$fW on the cold reservoir.
\end{table*}

\section{Validity and the role of the SQUID chain}\label{sec:chain}

The results above rest on a linear-circuit description, which requires four conditions: (A) the Josephson elements respond linearly, as inductances; (B) phase slips are absent; (C) the circuit is small enough to be described by lumped elements; and (D) the junctions are free of quasiparticle dissipation over the thermal band. We examine each condition quantitatively in Appendix~\ref{sec:validity}. For the parameters of Fig.~\ref{fig:spectra}, the estimates of Appendix~\ref{sec:validity} support the validity of the linear-circuit description below approximately $150\,$mK: the circuit must be smaller than $\lambda_{\rm th}/70$, i.e., $\lesssim0.8\,$mm at $100\,$mK, photons above the gap of Al carry a negligible fraction of the heat, and the most critical element is the OFF-state series chain, whose SQUIDs have the smallest Josephson energy, $E_{J,\rm off}=dE_{J0}$. In the OFF state of the complementary switch the cold reservoir is short-circuited by the shunt, so that the noise current through the series chain is generated almost entirely by $R_h$, and the relevant temperature is $T_h$. At the operating point of Figs.~\ref{fig:inasoi} and \ref{fig:dyn}, $T_h=300\,$mK, the chain with $N=5$ gives $\langle\delta\varphi^2\rangle_{\rm coll}\simeq0.08$ and $\Delta U/k_BT_h\simeq5$, outside the range of validity. The photonic calculation, however, depends on the chain only through $L_{\rm on}$, $L_{\rm off}$ and $C_J/N$, which at fixed critical-current density do not depend on $N$. Figures~\ref{fig:spectra}, \ref{fig:inasoi} and \ref{fig:dyn} therefore apply unchanged, within the linear-circuit model, to the chain of $N=10$ SQUIDs recommended below ($I_{c0}=6\,\mu$A, $C_J=20\,$fF), for which $\langle\delta\varphi^2\rangle_{\rm coll}\simeq0.02$ and $\Delta U/k_BT_h\simeq 9.5$ at the operating point; the thermal excitation of the local plasma modes adds $\simeq0.05$, whereas their zero-point fluctuations, $\simeq0.26$, only renormalize the inductances (Appendix~\ref{app:lin}). Conditions (A) and (B) both depend on the Josephson energy of each SQUID in the OFF state, and this is where the chain becomes essential.

\begin{figure}[!t]
  \centering
  \includegraphics[width=\columnwidth]{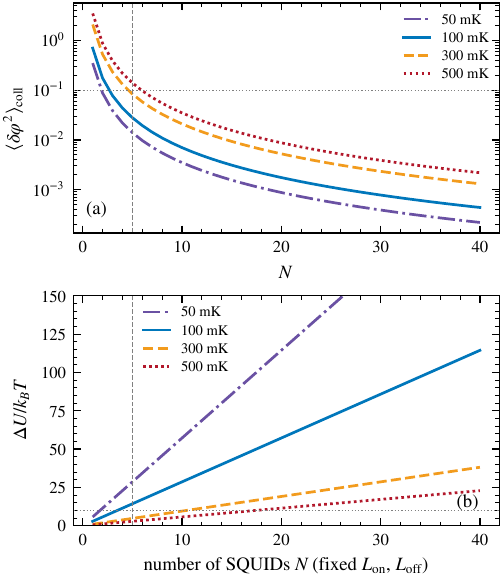}
  \caption{Chain versus single SQUID at fixed $L_{\rm on}=0.55\,$nH and $d=1\,\%$, for sinusoidal SQUIDs. (a) Classical collective contribution to the phase fluctuations across one SQUID in the OFF state and (b) phase-slip barrier in units of $k_BT$, from Eq.~(\ref{eq:chainN}), at $T=50\,$mK (dash-dotted), $100\,$mK (solid), $300\,$mK (dashed) and $500\,$mK (dotted). Horizontal dotted lines mark $\langle\delta\varphi^2\rangle=0.1$ and $\Delta U/k_BT=10$; the vertical dashed line marks the nominal $N=5$.}
  \label{fig:chain}
\end{figure}

The circuit of Fig.~\ref{fig:circuit} is specified by two inductances per switching element, $L_{\rm on}$ and $L_{\rm off}=L_{\rm on}/d$. In principle, a single SQUID with $I_{c0}=\Phi_0/2\pi L_{\rm on}$ would provide them. For the parameters of Fig.~\ref{fig:spectra} this means $I_{c0}\simeq0.6\,\mu$A and, in the OFF state, $I_c(\Phi_0/2)=dI_{c0}\simeq6\,$nA. A chain distributes the same inductance over $N$ SQUIDs, each with an $N$ times larger critical current and an $N$ times smaller inductance. Let $E_L=(\Phi_0/2\pi)^2/L_{\rm on}$ be the inductive energy of the chain, i.e., the Josephson energy of the single-SQUID realization at $\Phi=0$; for our parameters $E_L/k_B\simeq14\,$K. The other energy scales follow from it: each SQUID has $E_{J0}=NE_L$ at $\Phi=0$ and $E_{J,\rm off}=dE_{J0}$ at half flux, each of its two junctions has a Josephson energy $\simeq E_{J0}/2$, and $E_C=e^2/2C_J$ is the charging energy of one SQUID (its two junctions in parallel). At fixed $L_{\rm on}$ and $L_{\rm off}$, each SQUID of the chain has $E_{J,\rm off}=NdE_L$ in the OFF state, and the expressions for $\langle\delta\varphi^2\rangle$ (classical collective contribution) and $\Delta U$ \chg{derived in Appendix~\ref{sec:validity}} yield
\begin{equation}
  \langle\delta\varphi^2\rangle_{\rm coll}=\frac{k_BT}{dN^2E_L},\qquad \frac{\Delta U}{k_BT}=\frac{2NdE_L}{k_BT} .
  \label{eq:chainN}
\end{equation}
The phase fluctuations decrease as $N^{-2}$. One factor of $N$ arises because the thermal current produces an $N$ times smaller phase drop across each SQUID, the other because each SQUID is $N$ times stiffer. The phase-slip barrier increases linearly with $N$, so that the activation rate per SQUID is suppressed exponentially [Figs.~\ref{fig:chain}(a) and (b)]. The $N^{-2}$ scaling refers to the collective mode only and does not represent the total thermal variance of the phase of each SQUID. If the internal modes were thermally populated in the classical regime, the local variance would be of order $k_BT/E_{J,\rm off}$, which scales as $N^{-1}$. For our parameters, however, these local plasma modes lie mostly in the quantum regime, $\hbar\omega_J/k_B\simeq0.7\,$K, and their contribution is discussed in Appendix~\ref{app:lin}.

A single SQUID ($N=1$) at $100\,$mK has $\langle\delta\varphi^2\rangle_{\rm coll}\simeq0.7$ and $\Delta U/k_BT\simeq2.9$, and, at the same critical-current density, $E_{J,\rm off}/E_C\simeq0.3$. Its OFF state is therefore not a linear inductance but a strongly nonlinear and dissipative phase-diffusion element~\cite{Tinkham1996}, i.e., the regime of photonic heat transport through a single Josephson junction in a resistive environment~\cite{Subero2023,LevyYeyati2024}. Already $N=5$ brings these figures to $0.028$ and $14$, and $N=20$ to $1.7\times10^{-3}$ and $57$. The condition $\Delta U/k_BT\gtrsim10$ requires $N\gtrsim11$ at $300\,$mK and $N\gtrsim18$ at $500\,$mK, whereas at $50\,$mK it is met for $N\geq2$. \emph{A chain of SQUIDs thus provides the same inductance as a single SQUID, but with a Josephson energy per element that is $N$ times larger, which makes the inductive response virtually insensitive to thermal fluctuations at the operating temperatures.}

The ideal chain preserves the relevant circuit parameters, as in the Josephson-junction arrays used as superinductances~\cite{Manucharyan2009,Masluk2012}. At fixed critical-current density the junction capacitance scales as $C_J\propto I_{c0}\propto N$, so that both the chain capacitance $C_J/N$ and the plasma frequency $\omega_J$ are independent of $N$, and the high-frequency floor of Sec.~\ref{sec:compl} does not deteriorate. At the same time, $E_C\propto1/N$, so that $E_{J,\rm off}/E_C\propto N^2$ and the zero-point phase fluctuations decrease as $1/N$ (Appendix~\ref{sec:validity}). The length of the chain is limited by two other effects. (i) The loop inductance $L_{\rm loop}$ of each SQUID modifies the effective asymmetry. To first order in the screening parameter $\beta_L=2\pi L_{\rm loop}I_{c0}/\Phi_0=NL_{\rm loop}/L_{\rm on}$~\cite{Tinkham1996}, we find $L_{\rm on}/L_{\rm off}=d_{\rm eff}\simeq d-\beta_L/4$ for $d>\beta_L/4$, independently of how $L_{\rm loop}$ is distributed between the two arms (Appendix~\ref{app:loop}). Within the low-frequency inductive description, the photonic results of this work hold with $d$ replaced by $d_{\rm eff}$, which can be measured directly from the flux modulation of the inductance of the chain. For Al loops, $L_{\rm loop}\simeq1$--$5\,$pH is realistic, which for $N=10$ gives $\beta_L/4\simeq0.5$--$2\,\%$, comparable with $d$. The effective asymmetry is therefore a design parameter. For $d<\beta_L/4$ the screening still yields a finite $d_{\rm eff}$, but the SQUID develops two degenerate minima separated by a small barrier, a regime that we do not consider here. Requiring both $\beta_L/4\lesssim d$ and $\Delta U/k_BT_h\gtrsim10$ limits the loop inductance to $L_{\rm loop}\lesssim0.8\,d^2(\Phi_0/2\pi)^2/k_BT_h$, i.e., $\simeq2\,$pH for $d=1\,\%$ at $300\,$mK, independently of $N$ and $R$ (Appendix~\ref{app:loop}). When $d_{\rm eff}$ is small, the OFF state becomes more sensitive to phase fluctuations, which must then be evaluated with $d_{\rm eff}$, and for $\beta_L/4\gtrsim d$ the OFF-state potential is no longer a simple cosine; a quantitative analysis of this regime is left to specific devices. (ii) The chain must remain small compared with $\lambda_{\rm th}$ [Eq.~(\ref{eq:lumped})], which is easily satisfied by micrometer-sized SQUIDs. A chain of about ten SQUIDs, each with $I_{c0}\simeq N\times0.6\,\mu$A and $d_{\rm eff}\simeq1\,\%$, is therefore a good compromise: for $N=10$ it gives $\Delta U/k_BT\simeq9.5$ at $300\,$mK, at the edge of the operational criterion $\Delta U/k_BT\gtrsim10$, which is met strictly for $N\geq11$ ($\Delta U/k_BT\simeq10.5$).

Finally, antiphase operation does not require two independent control lines. If the shunt loops carry a static offset of $\Phi_0/2$, e.g., from a separate dc bias line, so that $\Phi_p=\Phi_s+\Phi_0/2$, a single flux line coupled equally to both chains switches the device between $\Phi_s=0$ (ON) and $\Phi_s=\Phi_0/2$ (OFF).

\section{Conclusions}\label{sec:concl}

In conclusion, we have theoretically investigated the limits and the design of broadband, non-galvanic photonic heat switches. Lumped, lossless and reciprocal series switches whose OFF state retains a finite inductance host a perfectly transmitted Foster window, which bounds their contrast to $r\leq1/d$\chg{, a bound that is exact when the junction capacitances are neglected and is confirmed numerically when they are included}. A shunt across the cold reservoir, biased in antiphase, suppresses the transmission of this window by impedance mismatch and yields $r\simeq1/4d_s^2$ in the plateau regime and $r_{\max}\propto d^{-4}$ at fixed efficiency, in an intermediate range of asymmetries. While series--shunt topologies are standard in microwave engineering, these results identify the constraint that limits the broadband thermal contrast and turn its removal into quantitative design rules (Table~\ref{tab:summary}).

The headline contrast, $r\simeq3\times10^3$, assumes lossless Al/AlO$_x$ junctions with sinusoidal current--phase relation, $d=1\,\%$ and negligible parasitic loads; even in the conservative scenario of Table~\ref{tab:summary}, the complementary topology improves the contrast by more than one order of magnitude over the series-only switch. On InAsOI, the relaxation-rate contrast is set by the electron--phonon crossover of the reservoirs, ON transitions occur within $\simeq130\,$ns, and chains of about ten SQUIDs, whose effective asymmetry includes the screening of the loop inductance, keep the inductive response insensitive to thermal fluctuations at the operating point. With Cu reservoirs of the same volume, $r_{\rm eff}$ at $50\,$mK drops from $\simeq270$ to $\simeq1.6$, and the transitions become about two orders of magnitude slower.

Another potential direction is a genuine photonic heat transistor. The strong ON/OFF nonlinearity of the complementary topology suggests that, if the impedance of the shunt (or series) element were set by the temperature of a third reservoir rather than by flux, for instance through a temperature-dependent kinetic or Josephson inductance, a small heat input to that reservoir could switch a much larger heat current, yielding $A_{\rm th}>1$. Our results provide quantitative design rules for photonic heat switches, routers, transistors and thermal logic elements, and could prove useful for heat management in superconducting quantum circuits~\cite{Gubaydullin2022,Pioldi2025}.

\section*{Data availability}
The data supporting the findings of this article were generated by numerically evaluating the expressions derived herein and can be fully regenerated using the information provided in the paper. The data and code used to produce the figures in this manuscript are available from the author upon \chg{reasonable} request. 

\begin{acknowledgments}
The author thanks A. Braggio for valuable discussions. 
The author also acknowledges the \chg{use of AI tools for cross-checking the analytical derivations, for independent numerical verification of the results, and for assistance with proofreading and reviewing the article, and} accepts full responsibility for the content of this work.

\end{acknowledgments}

\appendix

\section{Optional shunt on the hot reservoir}\label{sec:hot}

A shunt across the cold reservoir is sufficient for the switching action. A second, identical shunt across the hot reservoir [dashed in Fig.~\ref{fig:circuit}(b)], biased in phase with the first, improves the switch further, but only partially, as we show below.

\textit{Effect on the background.} The hot reservoir acts as a Johnson--Nyquist noise source, i.e., a voltage source with spectral density $\propto R$ in series with $R$~\cite{Nyquist1928,Pascal2011}. A shunt $i\omega L_p$ across it turns it, by Th\'evenin's theorem, into an equivalent source whose open-circuit voltage is reduced by the divider factor $|i\omega L_p/(R+i\omega L_p)|\simeq\omega L_p/R$ and whose internal impedance is $Z_h^{\rm eff}$ of Eq.~(\ref{eq:Zceff})~\cite{Pozar2012}. In Eq.~(\ref{eq:tau}) this appears as the replacement $R\to{\rm Re}\,Z_h^{\rm eff}\simeq(\omega L_p^{\min})^2/R$ in the numerator. In the window of Eq.~(\ref{eq:window}) the plateau of Eq.~(\ref{eq:plateau}) becomes
\begin{equation}
  \tau_{\rm off}^{(2)}(\omega)\simeq4\left(\frac{L_p^{\min}}{L_{\rm off}}\right)^2\left(\frac{\omega L_p^{\min}}{R}\right)^2,
\end{equation}
which is no longer flat. Averaging over the thermal spectrum with the weight $K(x)$ and using $\int_0^\infty x^2K(x)\,dx=4\pi^4/15$ gives
\begin{equation}
  \frac{r^{(2)}}{r^{(1)}}\simeq\frac{\eta^{(2)}}{\eta^{(1)}}\left[\frac{4\pi^2}{5}\,\kappa_p^2\right]^{-1},
  \label{eq:hotgain}
\end{equation}
where $r^{(1)}$ and $r^{(2)}$ are the contrasts with one and two shunts, and $\eta^{(1)}$ and $\eta^{(2)}$ the corresponding ON-state efficiencies (see \textit{Costs} below). Equation~(\ref{eq:hotgain}) holds for $\kappa_p\ll1$ and neglects the rematched resonance discussed below. For our parameters $\kappa_p=0.048$ at $100\,$mK, giving a gain of $\simeq52$; the full calculation, which includes the resonance, yields $r^{(2)}=2.2\times10^5$.

\textit{Effect on the Foster resonance.} The two shunts do not multiply their effect at $\omega_0$. With both reservoirs shunted, the two resistances seen by the loop are again equal, ${\rm Re}\,Z_h^{\rm eff}={\rm Re}\,Z_c^{\rm eff}$, and the resonance is matched again, $\tau(\omega_0)=1$. Its width, however, is now set by the small effective resistance, $\Gamma^{(2)}\simeq{\rm Re}\,Z^{\rm eff}(\omega_0)/L_{\rm off}$, and integrating gives $G_{\rm res}^{(2)}=G_{\rm res}/2$. The resonance, negligible compared with the leakage of the one-shunt switch, is only halved. It is therefore a sizable part of the much smaller two-shunt leakage: about $59\,\%$ of $G_{\rm off}^{(2)}$ at $50\,$mK and $23\,\%$ at $100\,$mK, whereas it is negligible at $300\,$mK. Without it, $r^{(2)}$ would reach $6\times10^5$ and $3\times10^5$ at $50$ and $100\,$mK. Because of its small width, we computed this contribution separately, with adaptive quadrature over a window of up to $\pm10^3\,\Gamma^{(2)}$ around $\omega_0$: the total $G_{\rm off}^{(2)}$ changes by less than $0.1\,\%$ when the window is varied, and the resonant part agrees within $2\,\%$ with the Lorentzian value $G_{\rm res}/2$. Its width, $\Gamma^{(2)}/2\pi\sim2\,$kHz, corresponds to a quality factor of $\sim2\times10^4$, so that even a small dielectric loss in the coupling capacitors suppresses it: for $\tan\delta\sim10^{-3}$ (HfO$_2$) the loss resistance $\tan\delta/\omega_0C\simeq0.02\,\Omega$ exceeds ${\rm Re}\,Z^{\rm eff}(\omega_0)\simeq7\times10^{-4}\,\Omega$ and reduces the contribution of the resonance by about an order of magnitude. The dielectric loss, however, is itself an additional dissipative channel, whose effect on the heat balance depends on the temperature of the dielectric and on its thermal coupling to the environment.

\textit{Costs.} In the ON state both reservoirs are shunted by $L_p^{\max}$. The two effective impedances are then equal and Eq.~(\ref{eq:tau}) gives $\tau_{\rm on}=u^2/(1+u^2)$, with corner frequency $\omega_p$ instead of $\omega_p/2$. Since $\int_0^\infty du/(1+u^2)=\pi/2$, the prefactor of Eq.~(\ref{eq:eta}) doubles to $3/2\pi$, giving $\eta=0.83$, $0.90$ and $0.93$ at $50$, $100$ and $300\,$mK. The second shunt must also be flux biased, although not necessarily by a separate line: with a static offset and suitable mutual inductances, the two shunts can be driven by the same line, as for the antiphase operation of Sec.~\ref{sec:chain}. Moreover, at high temperature the gain drops to about $2$ ($300\,$mK), because the high-frequency floor discussed \chg{in Sec.~\ref{sec:num}} is not affected by the hot-side shunt.

The second shunt is therefore worthwhile only when the largest contrast is needed below $\sim50\,$mK, or when a geometrically symmetric device is preferred, e.g., in thermal logic and routing, where the two reservoirs exchange roles. The single-shunt network is already reciprocal in the linear model, so that its conductance does not change when the roles of the reservoirs are exchanged; the symmetric configuration differs only in geometry, in its response to parasitic elements, and in the conditions of control and thermalization. In the rest of this work we consider the single-shunt configuration.

\section{Leakage integral}\label{app:leak}

Here we derive Eq.~(\ref{eq:glasser}). Let $F(u)=4R^2/(4R^2+u^2)$ and $u(\omega)=a\omega-b/\omega$ with $a,b>0$. Since $du/d\omega=a+b/\omega^2>0$, $u$ increases monotonically from $-\infty$ at $\omega\to0$ to $+\infty$ at $\omega\to\infty$. Solving $a\omega^2-u\omega-b=0$ for the positive root gives
\begin{equation}
\omega(u)=\frac{u+\sqrt{u^2+4ab}}{2a},\qquad
\frac{d\omega}{du}=\frac{1}{2a}\left[1+\frac{u}{\sqrt{u^2+4ab}}\right].
\end{equation}
Hence
\begin{align}
\int_0^\infty F(a\omega-b/\omega)\,d\omega & \nonumber
\\=\frac{1}{2a}\int_{-\infty}^{\infty}F(u)\,du+&\frac{1}{2a}\int_{-\infty}^{\infty}\frac{u\,F(u)}{\sqrt{u^2+4ab}}\,du .
\end{align}
Since $F$ is even, the second integrand is odd and its integral vanishes; this is the only place where $b$, and thus $C$, appears. The first integral is elementary, $\int_{-\infty}^\infty F\,du=2R\,[\arctan(u/2R)]_{-\infty}^{\infty}=2\pi R$, which gives Eq.~(\ref{eq:glasser}). The same argument holds for any even and integrable $F$, which is the content of Glasser's master theorem~\cite{Glasser1983}.

\section{Exact contrast bound in the inductive approximation}\label{app:exact}

To elucidate the physical origin of the contrast bound, we consider the inductive approximation of the Josephson junctions, neglecting their intrinsic capacitances. Within this approximation, we show that the bound $r\leq1/d$ holds exactly for arbitrary coupling capacitance and temperature, without invoking the Rayleigh--Jeans limit. In the series-only switch, the loop reactance and the transmission of Eq.~(\ref{eq:tauseries}) read
\begin{equation}
  X_L(\omega)=L\omega-\frac{b}{\omega},\qquad
  \tau_L(\omega)=\frac{4R^2}{4R^2+X_L^2(\omega)},
  \label{eq:E1}
\end{equation}
with $b=2/C$ and $L=L_{\rm on}$ or $L_{\rm off}$, and the photonic thermal conductance is
\begin{align}
  G_\gamma(L,T)=\frac{k_B}{2\pi}\int_0^\infty K\!\left(\frac{\hbar\omega}{k_BT}\right)\tau_L(\omega)\,d\omega, \nonumber
  \\K(x)=\frac{x^2}{4\sinh^2(x/2)} .
  \label{eq:E2}
\end{align}
The kernel decreases strictly for $x>0$, since $K'(x)=K(x)\,[2/x-\coth(x/2)]$ and $\coth y>1/y$ for $y>0$.

Since $dX_L/d\omega=L+b/\omega^2>0$, for any $u>0$ the condition $|X_L(\omega)|\leq u$ defines a single frequency interval $[\omega_-,\omega_+]$, with
\begin{equation}
  \omega_\pm(L,u)=\frac{\sqrt{u^2+4Lb}\pm u}{2L} .
  \label{eq:E4}
\end{equation}
Its width obeys the exact relation
\begin{equation}
  L\,(\omega_+-\omega_-)=u,
  \label{eq:E5}
\end{equation}
independently of the coupling capacitance. Moreover, differentiating $X_L(\omega_\pm)=\pm u$ with respect to $L$ gives
\begin{equation}
  \frac{\partial\omega_\pm}{\partial L}=-\frac{\omega_\pm}{L+b/\omega_\pm^2}<0 .
  \label{eq:E6}
\end{equation}
Increasing the inductance therefore narrows each window in proportion to $1/L$ and shifts both its edges toward lower frequencies, where the thermal kernel is larger. To make this quantitative, we write $\mathcal{K}_T(\omega)=K(\hbar\omega/k_BT)$ and parametrize each interval by $\omega=(1-s)\,\omega_-+s\,\omega_+$, with $0\leq s\leq1$. Equation~(\ref{eq:E5}) then gives
\begin{equation}
  J(L,u)\equiv L\int_{\omega_-}^{\omega_+}\mathcal{K}_T(\omega)\,d\omega
  =u\int_0^1\mathcal{K}_T\big[(1-s)\,\omega_-+s\,\omega_+\big]\,ds .
  \label{eq:E7}
\end{equation}
Since $\omega_-$ and $\omega_+$ decrease with $L$ and $\mathcal{K}_T$ decreases with frequency, the integrand increases with $L$ for every $s$, so that $J(L,u)$ increases with $L$ for every $u>0$.

The full transmission is a positive superposition of these windows, by the elementary identity
\begin{equation}
  \tau_L(\omega)=\int_{|X_L(\omega)|}^{\infty}\rho(u)\,du,\qquad
  \rho(u)=\frac{8R^2u}{(4R^2+u^2)^2}>0 .
  \label{eq:E8}
\end{equation}
Inserting Eq.~(\ref{eq:E8}) into Eq.~(\ref{eq:E2}) and interchanging the two integrations, which is allowed since the integrand is nonnegative, yields
\begin{equation}
  L\,G_\gamma(L,T)=\frac{k_B}{2\pi}\int_0^\infty\rho(u)\,J(L,u)\,du .
  \label{eq:E9}
\end{equation}
Every contribution on the right-hand side increases with $L$, and so does $L\,G_\gamma(L,T)$. For $L_{\rm off}=L_{\rm on}/d$ we therefore obtain
\begin{equation}
  L_{\rm off}G_{\rm off}\geq L_{\rm on}G_{\rm on},\qquad r\leq\frac{1}{d},
  \label{eq:E10}
\end{equation}
at any temperature and for any $C$, including the galvanic limit $C\to\infty$ ($b=0$).

The meaning of the inequality becomes transparent with the exact spectral weight of Eq.~(\ref{eq:glasser}), $\int_0^\infty\tau_L\,d\omega=\pi R/L$. Defining the transmission-weighted kernel $\langle K\rangle_L=\int_0^\infty\mathcal{K}_T\,\tau_L\,d\omega\big/\int_0^\infty\tau_L\,d\omega$, the contrast can be written exactly as
\begin{equation}
  r=\frac{1}{d}\,\frac{\langle K\rangle_{\rm on}}{\langle K\rangle_{\rm off}},
  \label{eq:E11}
\end{equation}
with $\langle K\rangle_{\rm on}\leq\langle K\rangle_{\rm off}$ by Eq.~(\ref{eq:E10}). Increasing the inductance reduces the integrated transmission as $1/L$, but it also shifts the transmission toward lower frequencies, where the thermal kernel is larger. This spectral redistribution prevents the conductance from decreasing faster than $1/L$. In the Rayleigh--Jeans limit both averages tend to $1$, and $r\to1/d$. Finally, since $P_\gamma(T_h,T_c)=\int_{T_c}^{T_h}G_\gamma(T)\,dT$ for temperature-independent circuit parameters, integrating Eq.~(\ref{eq:E10}) between the reservoir temperatures also gives $r_P\leq1/d$ for the nonlinear power ratio.

The inductive approximation allows us to establish the contrast bound through a particularly transparent analytical argument. The inclusion of finite \chg{junction} capacitances leads to a considerably more involved mathematical treatment, which is beyond the scope of the present Appendix. Nevertheless, the robustness of the bound against finite junction capacitances is confirmed by the numerical results presented in the main text.

\section{ON-state efficiency and contrast of the series-only switch}\label{app:eta}

In this Appendix we derive the bound of Eq.~(\ref{eq:bound}). In the ON state the coupling capacitors are transparent above a few tens of MHz, $2/\omega C\ll R$, and Eq.~(\ref{eq:tauseries}) with $X\simeq\omega L_{\rm on}$ gives
\begin{equation}
  \tau_{\rm on}(\omega)\simeq\frac{4R^2}{4R^2+\omega^2L_{\rm on}^2}=\left[1+\left(\frac{\omega L_{\rm on}}{2R}\right)^2\right]^{-1}.
  \label{eq:tauon}
\end{equation}
Inserting Eq.~(\ref{eq:tauon}) into $G_\gamma$ and changing variable to $x=\hbar\omega/k_BT$ [so that $d\omega=(k_BT/\hbar)\,dx$ and $\omega L_{\rm on}/2R=\alpha x/2$] yields
\begin{equation}
  G_{\rm on}=\frac{k_B^2T}{h}\int_0^\infty dx\,\frac{K(x)}{1+\alpha^2x^2/4},
  \label{eq:Gon}
\end{equation}
with $\alpha$ defined in Eq.~(\ref{eq:alpha}). Since $\int_0^\infty K(x)\,dx=\pi^2/3$, setting $\alpha=0$ in Eq.~(\ref{eq:Gon}) gives $G_Q$, and the ON-state efficiency is
\begin{equation}
  \eta(\alpha)=\frac{G_{\rm on}}{G_Q}=\frac{3}{\pi^2}\int_0^\infty dx\,\frac{K(x)}{1+\alpha^2x^2/4}.
  \label{eq:etaalpha}
\end{equation}
For $\alpha\to0$, $\eta\to1$. For $\alpha\gg1$ the integrand is appreciable only for $x\lesssim2/\alpha\ll1$, where $K(x)\simeq1$, so that $\int_0^\infty dx/(1+\alpha^2x^2/4)=\pi/\alpha$ and $\eta\simeq3/(\pi\alpha)$. To compare with the OFF state we express Eq.~(\ref{eq:leak}) through the same parameter: with $L_{\rm off}=L_{\rm on}/d=\alpha\hbar R/(dk_BT)$,
\begin{equation}
  \frac{G_{\rm off}}{G_Q}\simeq\frac{3hR}{2\pi^2k_BT}\,\frac{dk_BT}{\alpha\hbar R}=\frac{3\,d}{\pi\alpha}.
  \label{eq:goffalpha}
\end{equation}
Dividing Eq.~(\ref{eq:etaalpha}) by Eq.~(\ref{eq:goffalpha}) yields Eq.~(\ref{eq:bound}) of the main text. For $\alpha\to\infty$ the asymptotic form $\eta\simeq3/\pi\alpha$ gives $\alpha\eta(\alpha)\to3/\pi$, i.e., $r\to1/d$.

\section{Validity of the linear-circuit description}\label{sec:validity}

The results of the main text rely on four assumptions. (A) The Josephson elements respond linearly, as inductances. (B) Phase slips are absent. (C) The circuit is small enough to be described by lumped elements. (D) The junctions are free of quasiparticle dissipation over the thermal band. We now examine each assumption quantitatively for the parameters of Fig.~\ref{fig:spectra}. Throughout, we assume a sinusoidal current--phase relation, so that $I_c(\Phi)$ is given by the expression below Eq.~(\ref{eq:Zs}).

\subsection{Phase fluctuations and linearity}\label{app:lin}

A Josephson element behaves as a linear inductance only as long as the phase across it remains close to the minimum $\varphi_0$ of its potential. In this Appendix we estimate the phase fluctuations of the SQUIDs, check that they are small, and evaluate how they modify the inductances. The most demanding element is the series chain in the OFF state, since each of its SQUIDs has the smallest Josephson energy, $E_{J,\rm off}=dE_{J0}$, related to its inductance by $L_{\rm off}/N=(\Phi_0/2\pi)^2/E_{J,\rm off}$.

\textit{Criterion.} Expanding the potential of one SQUID, $-E_J\cos(\varphi_0+\delta\varphi)$, around the minimum gives, apart from a constant, $E_J(\delta\varphi^2/2-\delta\varphi^4/24)$~\cite{Vool2017}. The quadratic term defines the inductance and the quartic term is the leading nonlinearity. For Gaussian fluctuations $\langle\delta\varphi^4\rangle=3\langle\delta\varphi^2\rangle^2$, so that the ratio between the averaged quartic and quadratic terms is $\langle\delta\varphi^2\rangle/4$. The linear description therefore requires $\langle\delta\varphi^2\rangle\ll1$. Two sources of fluctuations contribute: the thermal noise of the resistors and the zero-point motion of the plasma mode of each SQUID.

\textit{Thermal fluctuations.} The two resistors generate Johnson--Nyquist noise~\cite{Nyquist1928}, which drives a current $I$ around the loop, the same in every SQUID of the chain. In the OFF state the loop transmits mainly below $2R/2\pi L_{\rm off}\simeq0.87\,$GHz, whereas $k_BT/h\simeq2\,$GHz at $100\,$mK. The noise is thus essentially classical, and its variance follows from the equipartition theorem: the magnetic energy stored in the loop inductance holds on average $k_BT/2$, i.e., $L_{\rm off}\langle I^2\rangle/2=k_BT/2$~\cite{Devoret1997,Vool2017}. This result does not depend on the resistances \chg{or} on the coupling capacitors, which only set the bandwidth of the noise. Since the phase across one SQUID is $\delta\varphi=(2\pi/\Phi_0)(L_{\rm off}/N)\,I$, we obtain $\langle\delta\varphi^2\rangle=k_BT/NE_{J,\rm off}$, which coincides with Eq.~(\ref{eq:chainN}) of Sec.~\ref{sec:chain}. This is the classical contribution of the collective mode, in which all SQUIDs carry the same current; the internal modes of the chain are discussed below. For $I_{c0}=3\,\mu$A, $E_{J0}/k_B\simeq72\,$K and $E_{J,\rm off}/k_B\simeq0.72\,$K, so that $\langle\delta\varphi^2\rangle\simeq0.03$ at $100\,$mK and $\simeq0.08$ at $300\,$mK. In the ON state $E_J$ is $1/d=100$ times larger, and $\langle\delta\varphi^2\rangle\lesssim10^{-3}$. The \chg{ON-state} shunt chain, which forms a loop with $R_c$ and has the same inductance\chg{ ($L_p^{\max}=L_{\rm off}$)}, obeys the same estimate.

\textit{Effect on the inductance.} Fluctuations of this size keep the response linear, but they slightly soften the SQUIDs. The inductance of a Josephson element is set by the curvature of its potential at the minimum, $L=(\Phi_0/2\pi)^2/E_J$, since $\partial^2(-E_J\cos\varphi)/\partial\varphi^2=E_J$ at $\varphi=0$. When the phase fluctuates, the element responds instead to the curvature averaged over the fluctuations, $E_J\langle\cos\delta\varphi\rangle$. For Gaussian fluctuations $\langle\cos\delta\varphi\rangle=e^{-\langle\delta\varphi^2\rangle/2}$, so that the effective Josephson energy is reduced, and the inductance increased, by the factor $e^{\langle\delta\varphi^2\rangle/2}\simeq1+\langle\delta\varphi^2\rangle/2$. This self-consistent harmonic approximation is accurate as long as $\langle\delta\varphi^2\rangle\lesssim1$~\cite{Joyez2013}. With the thermal values above, $L_{\rm off}$ increases by $1.5\,\%$ at $100\,$mK and by $4\,\%$ at $300\,$mK. Since $G_{\rm off}\propto1/L_{\rm off}$ [Eq.~(\ref{eq:leak})], the OFF-state leakage decreases by the same amount, a negligible correction.

\textit{Zero-point fluctuations.} Each SQUID of the chain, with inductance $L_{\rm off}/N$ and capacitance $C_J$, also forms a harmonic oscillator, the plasma mode, at $\omega_J/2\pi\simeq15\,$GHz in the OFF state. Since $\hbar\omega_J/k_B\simeq0.7\,$K, this mode remains in its ground state, where the phase fluctuates with variance $\langle\delta\varphi^2\rangle_{\rm zp}=\pi Z_J/R_Q\simeq0.5$ for $N=5$~\cite{Devoret1997,Vool2017}. Here $Z_J=\sqrt{L_{\rm off}/NC_J}\simeq1\,{\rm k}\Omega$ is the characteristic impedance of the mode and $R_Q=h/4e^2\simeq6.5\,{\rm k}\Omega$. This value refers to the local LC model of each SQUID; in a real chain the mode structure, and hence $\langle\delta\varphi^2\rangle_{\rm zp}$, also depends on the capacitances to ground~\cite{Masluk2012}. Since $L_{\rm off}/N\propto1/N$ and, at fixed critical-current density, $C_J\propto N$, one has $Z_J\propto1/N$, so that these fluctuations are halved for $N=10$. These fluctuations are larger than the thermal ones, but they occur at $\omega_J$, far above the thermal band in which the loop operates. On the slower time scales relevant for heat transport, they do not make the response nonlinear but, as discussed above, renormalize the inductance~\cite{Joyez2013}: $L_{\rm off}$ increases by $e^{0.25}\simeq1.3$, whereas $L_{\rm on}$ increases by only $\simeq2.5\,\%$, since $Z_J$ is ten times smaller in the ON state. The ratio $L_{\rm on}/L_{\rm off}$ thus decreases by $\sim20\,\%$. For the complementary switch, whose plateau scales as $(L_p^{\min}/L_{\rm off})^2$, this reduces the OFF-state leakage by about one third. This renormalization is favorable for the contrast in the inductive plateau regime. At higher temperatures, however, the corresponding reduction of the OFF-state plasma frequency can enhance the capacitive leakage. Throughout this work we use the bare circuit parameters: $I_{c0}$, $d$, $L_{\rm on}$, $L_{\rm off}$ and the Josephson energies $E_{J0}$ and $E_{J,\rm off}=dE_{J0}$ are defined by the junction parameters through Eq.~(\ref{eq:Zs}), and the photonic results neglect the renormalization. Inductances measured on a real chain include it. The phase-slip barrier and the quantum phase-slip amplitude \chg{(Sec.~\ref{app:slips}), whose rate is set by the same mode,} are also evaluated with the bare $E_J$, since they refer to the full Josephson potential rather than to its harmonic approximation.

\textit{Local plasma modes.} Besides the collective mode, each SQUID has a local plasma mode at $\omega_J$, with $\hbar\omega_J/k_B\simeq0.7\,$K, which does not couple to the loop in an ideal chain~\cite{Masluk2012}. We assume that these modes remain in their ground state, whose fluctuations were discussed above, as expected if they thermalize with the phonon bath at $T_b$. At equilibrium at temperature $T$ their variance would instead be multiplied by $\coth(\hbar\omega_J/2k_BT)$~\cite{Devoret1997,Vool2017}, which at $300\,$mK adds $\simeq0.2\,\langle\delta\varphi^2\rangle_{\rm zp}$, i.e., $\simeq0.1$ for $N=5$ and $\simeq0.05$ for $N=10$, where $\langle\delta\varphi^2\rangle_{\rm zp}$ is halved. For $N=10$ at $300\,$mK the three contributions are thus $\simeq0.02$ (collective, classical), $\simeq0.05$ (thermal excitation of the local modes) and $\simeq0.26$ (zero point), and their sum within the local LC model is $\simeq0.33$. This sum is only an estimate, since a complete evaluation requires the normal modes of the chain. Moreover, the zero-point part renormalizes $E_J$, and hence the inductances, rather than producing dissipation in the thermal band, so that the linear-circuit description is not affected beyond this renormalization.

\textit{Range of validity.} The thermal estimate also sets a lower limit on the asymmetry. Requiring $\langle\delta\varphi^2\rangle\lesssim0.1$ with $E_{J,\rm off}=dE_{J0}$ gives $d\gtrsim10\,k_BT/NE_{J0}$, i.e., $d\gtrsim0.3\,\%$ at $100\,$mK and $\gtrsim0.8\,\%$ at $300\,$mK for $N=5$. The target $d=1\,\%$ satisfies this condition up to $\simeq350\,$mK for $N=5$, and over the whole temperature range considered for the chain of $N=10$ SQUIDs recommended in Sec.~\ref{sec:chain}. For smaller $d$ [\chg{shaded region in} Fig.~\ref{fig:rd}\chg{(a)}], the OFF-state SQUIDs become so soft that the quartic term of their potential is no longer negligible, and the linear results should be regarded as an extrapolation. Extending the linear regime to smaller $d$ requires a larger $NE_{J0}$, i.e., longer chains at fixed $L_{\rm on}$ (Sec.~\ref{sec:chain}). In summary, within these estimates and for the parameters of this work, both thermal and zero-point fluctuations leave the SQUIDs in the linear regime, and the dominant estimated correction is a modest renormalization of the inductances.

\subsection{Phase slips}\label{app:slips}

In a phase slip the phase across one SQUID jumps by $2\pi$, from one minimum of its Josephson potential to the next. Between two slips the SQUID behaves as the linear inductance considered so far. Each slip, instead, produces a short voltage pulse whose time integral is $\Phi_0$~\cite{Tinkham1996}, and a random sequence of slips acts as an additional dissipative channel in parallel with the inductance, which can carry photons that the inductance would reflect. The most exposed element is again the OFF-state series chain, whose SQUIDs have the lowest barrier between neighboring minima, $\Delta U=2E_{J,\rm off}$, i.e., $\Delta U/k_B\simeq1.4\,$K for our parameters.

To see how phase slips affect heat transport, recall that a thermal photon of frequency $\omega$ corresponds to a current oscillating at $\omega$ in the loop. The chain reflects this photon because the phase across each SQUID follows the current, which gives the inductive impedance $i\omega L$. If slips occur at a rate $\Gamma_{\rm ps}$, this holds only on time scales shorter than $1/\Gamma_{\rm ps}$: on longer time scales the random $2\pi$ jumps decorrelate the phase from the current, and the element dissipates energy like a resistance instead of storing it like an inductance~\cite{Tinkham1996}. The response of the chain thus crosses over from inductive for $\omega\gg\Gamma_{\rm ps}$ to dissipative for $\omega\lesssim\Gamma_{\rm ps}$, and only photons in the latter range can be transmitted through the slips. In the OFF state the transmission is concentrated at frequencies of the order of the Foster resonance, $\omega_0/2\pi\simeq0.1\,$GHz, and above (Sec.~\ref{sec:foster}), whereas lower frequencies are blocked by the coupling capacitors. A first condition for phase slips to be harmless is therefore that their total rate in the chain be much smaller than $\omega_0/2\pi$. They can occur either by thermal activation over the barrier or by quantum tunneling through it, and we discuss the two cases in turn.

\textit{Thermal phase slips.} The activation rate per SQUID is $\Gamma_{\rm TA}\simeq(\omega_J/2\pi)\exp(-\Delta U/k_BT)$~\cite{Tinkham1996}, with the attempt frequency $\omega_J/2\pi\simeq15\,$GHz. This is an order-of-magnitude estimate: the actual prefactor depends on the damping of the phase, as described by Kramers theory~\cite{Kramers1940,Hanggi1990}. Since $\Delta U/k_BT\simeq14$ at $100\,$mK and $\simeq4.8$ at $300\,$mK, the rate of the whole chain is $N\Gamma_{\rm TA}\sim5\times10^4\,$s$^{-1}$ at $100\,$mK, many orders of magnitude below $\omega_0/2\pi$, and $\sim5\times10^8\,$s$^{-1}$ at $300\,$mK, comparable with it. For sinusoidal SQUIDs, thermal phase slips are expected to be negligible below $\sim150\,$mK, where $\Delta U/k_BT\gtrsim10$, but not at $300\,$mK. The condition $\Delta U/k_BT\gtrsim10$ is an operational criterion, since the rate also depends on the attempt frequency and on the electromagnetic environment. Moreover, comparing $N\Gamma_{\rm TA}$ with $\omega_0/2\pi$ is a necessary rather than a sufficient condition. The relevant requirement is that the additional leakage through the slips be small compared with the OFF-state leakage itself, $\delta G_{\rm off}^{\rm ps}\ll G_{\rm off}$, which is much more demanding than a small correction to $G_Q$, since $G_{\rm off}/G_Q\sim10^{-4}$. We have not evaluated $\delta G_{\rm off}^{\rm ps}$ explicitly. At $100\,$mK, however, the chain becomes dissipative only below $N\Gamma_{\rm TA}/2\pi\sim10\,$kHz, three orders of magnitude below $1/RC\simeq2\pi\times11\,$MHz, where the coupling capacitors already block the transmission, so that $\delta G_{\rm off}^{\rm ps}$ is expected to be negligible. At $300\,$mK, instead, thermal slips act as a phase-diffusion resistance in parallel with $L_{\rm off}$~\cite{Tinkham1996}, which degrades the OFF state like the subgap resistance of Sec.~\ref{app:gap}. The remedy is a larger barrier, $\Delta U=2dE_{J0}$, obtained with longer chains at fixed $L_{\rm on}$ (Sec.~\ref{sec:chain}).

\textit{Quantum phase slips.} At low temperature the phase can also tunnel through the barrier. The relevant parameter is the ratio between the Josephson energy $E_J$, which sets the height of the barrier, and the charging energy $E_C=e^2/2C_J$, which sets the quantum fluctuations of the phase: the larger $E_J/E_C$, the more strongly the phase is localized in one well. For $E_J\gg E_C$ the tunneling amplitude between neighboring minima, i.e., the quantum phase-slip amplitude, is $\nu\simeq(4/\sqrt{\pi})\,(8E_J^3E_C)^{1/4}\exp(-\sqrt{8E_J/E_C})$~\cite{Matveev2002,Pop2010}, exponentially small in $\sqrt{E_J/E_C}$. For the OFF-state SQUIDs, with $C_J=10\,$fF, $E_C/k_B\simeq0.09\,$K and $E_{J,\rm off}/E_C\simeq7.7$, which gives $\nu/h\simeq13\,$MHz per SQUID. Assuming that the amplitudes of the $N$ SQUIDs add up constructively, which requires appropriate conditions on the offset charges and on the relative phases~\cite{Matveev2002}, one obtains an upper \chg{bound on the} coherent phase-slip frequency\chg{,} $N\nu/h\simeq70\,$MHz. This is not an incoherent rate of dissipative events. Such a rate also depends on the electromagnetic environment, on its fluctuation spectrum and on decoherence, and can scale as $\nu^2$ rather than $\nu$. For an isolated chain this would be comparable with $\omega_0/2\pi\simeq0.1\,$GHz, and quantum phase slips would not be negligible.

Two effects improve this estimate. The first is the electromagnetic environment. In the thermal band the chain sees the two reservoirs in series, i.e., an impedance $\sim2R=300\,\Omega$, much smaller than the resistance quantum $R_Q=h/4e^2\simeq6.5\,{\rm k}\Omega$. According to Schmid and Bulgadaev, a Josephson element in a resistive environment below $R_Q$ remains superconducting: dissipation localizes the phase and suppresses phase slips at low energies, so that the element retains its inductive character~\cite{Schmid1983,Bulgadaev1984}. This argument, however, applies only above $1/RC\simeq2\pi\times11\,$MHz, since at lower frequencies the coupling capacitors make the environment capacitive, and the Schmid--Bulgadaev picture is itself still debated~\cite{Murani2020,Kuzmin2025,Subero2023}. We therefore use this argument only qualitatively, not as a quantitative proof that phase slips are suppressed in the present capacitively coupled, frequency-dependent environment.

The second, more robust, effect is the length of the chain. At fixed $L_{\rm on}$ each of the $N$ SQUIDs must provide the inductance $L_{\rm on}/N$, so that its critical current, and thus $E_{J,\rm off}=dE_{J0}$, scales as $N$; for instance, $I_{c0}=3$ and $6\,\mu$A for $N=5$ and $10$ (Sec.~\ref{sec:chain}). At fixed critical-current density the junction area, and with it $C_J$, also scales as $N$, so that $E_C\propto1/N$. Hence $E_{J,\rm off}/E_C\propto N^2$, and the exponent $\sqrt{8E_{J,\rm off}/E_C}$ grows linearly with $N$. For $N=10$, $E_{J,\rm off}/E_C\simeq31$ and the frequency scale $N\nu/h$ drops to $\sim70\,$kHz, three orders of magnitude below $\omega_0/2\pi$, so that quantum phase slips become negligible even without the help of the environment. Photonic heat transport through a Josephson junction in a resistive environment has been studied in detail beyond the linear regime~\cite{Subero2023,LevyYeyati2024}; extending such approaches to the present switches is left for future work.

\subsection{Lumped-element regime}\label{app:lumped}

Throughout this work the circuit of Fig.~\ref{fig:circuit}(b) is described by lumped elements, i.e., by impedances that depend on frequency but not on position. This description fails when the lines connecting the reservoirs become comparable with the wavelength of the thermal photons. The lines then behave as transmission lines, and their standing-wave resonances, at lengths equal to multiples of half a wavelength, produce transmission windows that are absent in the lumped model~\cite{Pascal2011,Partanen2016}. Equation~(\ref{eq:lumped}) below gives the maximum length for which these effects can be neglected. It is obtained in three steps.

\textit{Phase accumulated along a line.} A wave of frequency $f$ \chg{traveling} along a line of length $\ell$ accumulates the phase $\theta(f)=2\pi\ell/\lambda(f)$, where $\lambda(f)=c/(\sqrt{\epsilon_{\rm eff}}\,f)$ is the guided wavelength and $\epsilon_{\rm eff}$ the effective permittivity of Sec.~\ref{sec:model}. When $\theta\ll1$, the line is equivalent to a series inductance and a shunt capacitance, with corrections of order $\theta^2$; when $\theta\sim1$ the phase delay can no longer be neglected~\cite{Pozar2012}. The usual rule of thumb in microwave engineering is $\ell\lesssim\lambda/10$, i.e., $\theta\lesssim0.6$~\cite{Pozar2012}. Since $\theta$ grows linearly with $f$, the criterion must hold at the highest frequency that carries a significant part of the heat.

\textit{Highest relevant frequency.} In linear response the fraction of $G_Q$ carried by photons with energy above $x_{\max}k_BT$ is
\begin{equation}
  F(x_{\max})=\frac{3}{\pi^2}\int_{x_{\max}}^\infty K(x)\,dx,
  \label{eq:Fx}
\end{equation}
where $K(x)=x^2e^x/(e^x-1)^2$ is the conductance kernel of Sec.~\ref{sec:model} and $3/\pi^2$ normalizes its integral to unity. Numerically, $F=7.6\,\%$ for $x_{\max}=5$, $1.8\,\%$ for $x_{\max}=7$, and $0.17\,\%$ for $x_{\max}=10$. We take $x_{\max}=7$, so that the band $f<f_{\max}=7k_BT/h$ carries $98\,\%$ of the thermal conductance; $f_{\max}\simeq44\,$GHz at $300\,$mK.

\textit{Maximum length.} The thermal wavelength of Eq.~(\ref{eq:lambda}) is the guided wavelength at the thermal frequency, $\lambda_{\rm th}=\lambda(f_T)$ with $f_T=k_BT/h$. Since $\lambda\propto1/f$, the wavelength at the upper edge of the band is $\lambda(f_{\max})=\lambda_{\rm th}\,f_T/f_{\max}=\lambda_{\rm th}/x_{\max}$. Applying the criterion $\ell\lesssim\lambda/10$ at $f_{\max}$ then gives
\begin{equation}
  \ell\lesssim\frac{\lambda(f_{\max})}{10}=\frac{\lambda_{\rm th}}{10\,x_{\max}}=\frac{\lambda_{\rm th}}{70}.
  \label{eq:lumped}
\end{equation}
This condition is conservative, i.e., sufficient but not necessary; the actual accuracy of the lumped model also depends on the characteristic impedance of the lines and on their terminations. Photons above $f_{\max}$ carry only $2\,\%$ of the heat, and at the thermal frequency $f_T$ the phase accumulated along a line of length $\lambda_{\rm th}/70$ is $2\pi/70\simeq0.09\,$rad, compared with $\simeq0.6\,$rad at $f_{\max}$. A line that violates Eq.~(\ref{eq:lumped}) still transports heat, as demonstrated over distances of the order of a meter~\cite{Partanen2016}, but its transmission must then be computed with the full transmission-line model. Equation~(\ref{eq:lumped}) provides a practical criterion based on the thermal conductance quantum. In the high-contrast OFF state, however, the relative contribution of the high-frequency tail can be larger, particularly when capacitive leakage dominates. The accuracy of the lumped-element approximation for the OFF-state conductance must then be assessed for the specific circuit.

\textit{Numbers.} For InAsOI the lines lie on the semi-insulating GaAs/InAlAs substrate, with $\epsilon_r\simeq13$ and $\epsilon_{\rm eff}\simeq(\epsilon_r+1)/2\simeq7$~\cite{Blakemore1982,Simons2001}. Then $\lambda_{\rm th}\simeq5.4\,$cm at $100\,$mK and $\simeq1.8\,$cm at $300\,$mK, and Eq.~(\ref{eq:lumped}) requires $\ell\lesssim0.8\,$mm and $\lesssim0.26\,$mm, respectively. These lengths comfortably accommodate the reservoirs, the SQUID chains and the bias lines of Fig.~\ref{fig:circuit}(b). The coupling capacitors must satisfy the same condition. A $100\,$pF parallel-plate capacitor with a $\sim20$-nm-thick HfO$_2$ dielectric ($\epsilon_r\simeq20$) occupies about $10^4\,\mu$m$^2$, i.e., a linear size of $\sim100\,\mu$m, well within the limit.

\subsection{Gap and quasiparticle dissipation}\label{app:gap}

The Josephson elements are lossless only for photon energies below the pair-breaking threshold, $\hbar\omega<2\Delta$, where $\Delta$ is the superconducting gap. Above it, photons break Cooper pairs and the response acquires a dissipative component, as described by Mattis--Bardeen theory~\cite{Mattis1958}. Using Eq.~(\ref{eq:Fx}), the fraction of the thermal conductance above threshold is $F(2\Delta/k_BT)$. For Al ($\Delta\simeq180\,\mu$eV, $2\Delta/h\simeq88\,$GHz), $2\Delta/k_BT\simeq14$ at $300\,$mK and $F\simeq6\times10^{-5}$: this is negligible.

\textit{Subgap dissipation.} Even below the threshold, a junction is not purely inductive if quasiparticles can tunnel through it. In the resistively shunted junction model, each junction is a Josephson inductance in parallel with a resistance~\cite{Tinkham1996}, which for a tunnel junction is the subgap resistance $R_{\rm sg}$. Since the density of thermally excited quasiparticles decreases as $e^{-\Delta/k_BT}$, $R_{\rm sg}$ exceeds the normal-state resistance $R_N$ by a factor that grows as $e^{\Delta/k_BT}$ for $T\ll T_c$~\cite{Tinkham1996}. In real junctions this growth eventually saturates at $R_{\rm sg}\simeq R_N/$\chg{$\gamma_D$}, where the Dynes parameter \chg{$\gamma_D$} describes the residual subgap states~\cite{Dynes1978,Pekola2010}. We adopt this phenomenological model, in which a constant subgap density of states gives a frequency-independent leakage conductance \chg{$\gamma_D G_N$}. It describes Al tunnel junctions well, \chg{in which $\gamma_D$} can originate from the electromagnetic environment~\cite{Pekola2010}, but it is not universal for every SIS configuration and frequency: other leakage mechanisms, e.g., pinholes or nonequilibrium quasiparticles, would require a specific model. Each SQUID contains two such junctions in parallel, so that it consists of its flux-dependent inductance in parallel with $R_{\rm sg}/2$. A chain of $N$ identical SQUIDs in series is then equivalent to its total inductance in parallel with $NR_{\rm sg}/2$, since a series of $N$ identical parallel $LR$ cells is equivalent to the parallel of their series. This resistance degrades the switch in two ways. (i) In the OFF state, the series chain behaves as a resistor above the crossover frequency at which $\omega L_{\rm off}=NR_{\rm sg}/2$, so that the plateau of Eq.~(\ref{eq:leakc}) is preserved only if the thermal photons lie below it, $NR_{\rm sg}/2\gg\omega L_{\rm off}$ for $\hbar\omega\sim k_BT$. (ii) In the ON state, the shunt chain absorbs a fraction $\simeq2R/N_pR_{\rm sg}$ of the transmitted power, which requires $N_pR_{\rm sg}/2\gg R$.

\textit{A criterion on the junctions.} Condition (i) can be turned into a requirement on the junctions alone. Each SQUID of the chain contains two junctions with critical current $I_c$, so that its ON-state inductance is $L_{\rm on}/N=\Phi_0/(2\pi\cdot2I_c)$ and its OFF-state inductance is $L_{\rm off}/N=L_{\rm on}/(Nd)$. Inserting these expressions into $NR_{\rm sg}/2\gg\omega L_{\rm off}$, the number of SQUIDs drops out and, with $\Phi_0/2\pi=\hbar/2e$, we obtain, up to a numerical factor of order unity that is irrelevant for a strong inequality,
\begin{equation}
  eI_cR_{\rm sg}\gg\frac{k_BT}{d}.
  \label{eq:IcRN}
\end{equation}
\chg{Its meaning is straightforward.} For a single junction, the ratio between the parallel resistance and the inductive reactance $\omega L_J$, with $L_J=\hbar/2eI_c$, at $\hbar\omega\sim k_BT$ is $R_{\rm sg}/\omega L_J\sim eI_cR_{\rm sg}/k_BT$. In the OFF state the inductance is larger by $1/d$, whereas $R_{\rm sg}$ is unchanged, so that this ratio must exceed $1/d$. For $d=1\,\%$, Eq.~(\ref{eq:IcRN}) requires $I_cR_{\rm sg}\gg1\,$mV at $100\,$mK and $\gg3\,$mV at $300\,$mK. Thermal and residual subgap contributions add. We describe them through the admittance of the junction, $Y(\omega)=I(\omega)/V(\omega)$, i.e., the inverse of its impedance, whose real part is the parallel conductance $1/R_{\rm sg}$. For a tunnel junction at phase $\varphi$, thermal quasiparticles give ${\rm Re}\,Y=\frac{1+\cos\varphi}{2}{\rm Re}\,Y_{\rm qp}(\omega)$, where in thermal equilibrium ${\rm Re}\,Y_{\rm qp}=G_N\,(4\Delta/\hbar\omega)\,e^{-\Delta/k_BT}\sinh(x)K_0(x)$, with $x=\hbar\omega/2k_BT$ and $K_0$ the modified Bessel function~\cite{Catelani2011}, while residual subgap states add $\simeq$\chg{$\gamma_D G_N$}~\cite{Dynes1978,Pekola2010}. For Al/AlO$_x$ junctions, $I_cR_N=\pi\Delta/2e\simeq0.28\,$mV~\cite{Ambegaokar1963}. At $100\,$mK the thermal term is negligible and \chg{$\gamma_D$}$\simeq10^{-4}$ gives $I_cR_{\rm sg}\simeq3\,$V; at $300\,$mK, for $\hbar\omega\simeq k_BT$ and $\varphi=\pm\pi/2$ as in the OFF state, the thermal term gives $R_{\rm sg}\simeq160\,R_N$ and $I_cR_{\rm sg}\simeq40\,$mV. Both exceed the bound of Eq.~(\ref{eq:IcRN}) by at least one order of magnitude. Conditions (i) and (ii) are thus satisfied. These estimates support the lossless approximation for the Al/AlO$_x$ tunnel junctions in the main operating range of $50$--$100\,$mK. At higher temperatures, a quantitative evaluation of the residual OFF-state leakage may require the inclusion of quasiparticle admittances and their associated thermal noise.

\section{Loop inductance of the SQUIDs}\label{app:loop}

Here we derive the effective asymmetry of a SQUID with finite loop inductance and the resulting limit on $L_{\rm loop}$. Screening in dc SQUIDs is treated extensively in the context of their critical current and noise~\cite{Tesche1977,Clarke2004}. In tunable resonators and parametric amplifiers, the linear inductance of a SQUID with finite $\beta_L$ is usually obtained numerically from the two-dimensional SQUID potential~\cite{Pogorzalek2017}, or from the closed-form expression for two arms in parallel~\cite{Paradkar2025}. We are not aware of an explicit derivation of the first-order result at $\Phi_0/2$ for asymmetric junctions, nor of the resulting limit on $L_{\rm loop}$. The two junctions have critical currents $I_a=(1+d)I_{c0}/2$ and $I_b=(1-d)I_{c0}/2$, where we assume $I_a\geq I_b$, i.e., $d\geq0$, without loss of generality, and each of them is in series with a part of the loop inductance, $L_a$ and $L_b$, with $L_a+L_b=L_{\rm loop}$. We write $L_{J0}=\Phi_0/2\pi I_{c0}$ and $\beta_L=L_{\rm loop}/L_{J0}$. Without transport current, fluxoid quantization reads $\varphi_a-\varphi_b+(2\pi/\Phi_0)(L_ai_a-L_bi_b)=2\pi\Phi/\Phi_0$, with arm currents $i_k=I_k\sin\varphi_k$. At $\Phi=\Phi_0/2$ it admits the solution without circulating current, $\varphi_a=0$ and $\varphi_b=\pi$, which has the lower energy of the two zero-circulating-current configurations, $-E_a+E_b<E_a-E_b$: the larger junction sits at phase $0$, the smaller one at $\pi$.

Around this point each junction behaves as an inductance $L_{Jk}=\Phi_0/(2\pi I_k\cos\varphi_k)$, i.e., $L_{Ja}=2L_{J0}/(1+d)>0$ and $L_{Jb}=-2L_{J0}/(1-d)<0$. The SQUID consists of the two arms in parallel, so that its inverse linear inductance is
\begin{equation}
  \begin{split}
  \frac{1}{L_{\rm SQ}}&=\frac{1}{L_{Ja}+L_a}-\frac{1}{|L_{Jb}|-L_b}\\
  &\simeq\frac{1}{L_{J0}}\left[d-\frac{(1+d)^2L_a+(1-d)^2L_b}{4L_{J0}}\right]
  \simeq\frac{d-\beta_L/4}{L_{J0}},
  \end{split}
  \label{eq:Lsq}
\end{equation}
to first order in $L_a$ and $L_b$ and for $d\ll1$. In the ON state ($\Phi=0$) both junctions sit at phase $0$ and $L_{\rm SQ}\simeq L_{J0}$, with corrections of order $\beta_L$. Hence $L_{\rm on}/L_{\rm off}\simeq d-\beta_L/4$, which depends only on the total loop inductance. The physical origin is \chg{intuitive}: in the OFF state the SQUID is the parallel combination of a positive and a nearly opposite negative inductance, whose difference is $d$. A positive inductance in series reduces the admittance of the positive arm and makes that of the negative arm more negative, so that both reduce the difference.

For $d>\beta_L/4$, the configuration without circulating current is stable, and Eq.~(\ref{eq:Lsq}) yields $d_{\rm eff}\equiv L_{\rm on}/L_{\rm off}\simeq d-\beta_L/4$, to leading order in both $d$ and $\beta_L$. For $d<\beta_L/4$, this configuration becomes unstable, and two degenerate minima with opposite circulating currents emerge. To describe both regimes, we eliminate the internal flux coordinate to first order in $\beta_L$. At $\Phi=\Phi_0/2$, a collective phase $\theta$ across the SQUID drives a circulating current $J\simeq(I_{c0}/2)\sin\theta$ through the loop. Relaxation of the internal flux reduces the Josephson energy by approximately $L_{\rm loop}J^2$, at the expense of a magnetic energy $L_{\rm loop}J^2/2$. The resulting net energy reduction is therefore $L_{\rm loop}J^2/2=E_{J0}(\beta_L/8)\sin^2\theta$, with $E_{J0}=(\Phi_0/2\pi)I_{c0}$. The effective Josephson potential thus reads
\begin{equation}
  U_{\rm eff}(\theta)\simeq-E_{J0}\left[d\cos\theta+\frac{\beta_L}{8}\sin^2\theta\right].
  \label{eq:Ueff}
\end{equation}
Its curvature at $\theta=0$ reproduces Eq.~(\ref{eq:Lsq}). For $d<\beta_L/4$, the minima move to $\cos\theta_0=4d/\beta_L$, and evaluating the curvature there gives
\begin{equation}
  d_{\rm eff}\simeq
  \begin{cases}
  d-\beta_L/4, & d\geq\beta_L/4,\\[2pt]
  \beta_L/4-4d^2/\beta_L, & d<\beta_L/4,
  \end{cases}
  \label{eq:deff}
\end{equation}
which we have verified by minimizing numerically the full energy of the SQUID, for both signs of $d$ and for ratios $L_a/L_b$ from $5/95$ to $95/5$. In particular, for identical junctions ($d=0$) one obtains $d_{\rm eff}\simeq\beta_L/4$, and the finite loop inductance provides an additional means of controlling the inductance modulation.

Close to the bifurcation at $d\simeq\beta_L/4$, however, the harmonic curvature vanishes and higher-order terms of the Josephson potential become essential. In the circulating-current regime, moreover, the two degenerate minima at $\pm\theta_0$ are separated by a barrier of only $E_{J0}(\beta_L/8)(1-4d/\beta_L)^2$. The linear-circuit approximation and the phase-slip estimates based on a purely sinusoidal potential must consequently be reconsidered in this regime. In what follows, we restrict the analytical design criterion to the asymmetry-dominated regime, $d>\beta_L/4$.

The loop inductance is limited by two requirements. Keeping the screening small compared with the junction asymmetry, $\beta_L/4\lesssim d$, requires $L_{\rm loop}\lesssim4dL_{J0}$, which favors a large $L_{J0}$, i.e., a small critical current per SQUID. The phase-slip barrier of each SQUID in the OFF state, $\Delta U=2NdE_L=2d\,(\Phi_0/2\pi)^2/L_{J0}$ [Eq.~(\ref{eq:chainN})], decreases instead with $L_{J0}$, and the condition $\Delta U\gtrsim10\,k_BT_h$ requires $L_{J0}\lesssim d\,(\Phi_0/2\pi)^2/5k_BT_h$. Combining the two conditions gives
\begin{equation}
  L_{\rm loop}\lesssim\frac{4}{5}\,\frac{d^2}{k_BT_h}\left(\frac{\Phi_0}{2\pi}\right)^2,
  \label{eq:Lloopmax}
\end{equation}
which depends neither on $N$ nor on $R$. For $d=1\,\%$ it gives $\simeq6$, $3$ and $2\,$pH at $T_h=100$, $200$ and $300\,$mK, and about four times larger values for $d=2\,\%$, e.g., $\simeq8\,$pH at $300\,$mK. Since $r\propto d^{-2}$ in the plateau regime, the product $r\,L_{\rm loop}^{\max}$ is approximately independent of $d$: larger loops cost contrast. Equation~(\ref{eq:Lloopmax}) assumes $\beta_L/4\ll d$, so that the OFF-state potential remains close to a cosine; when the effective asymmetry is instead set by the screening, the phase-slip barrier must be evaluated for the full SQUID potential. Equation~(\ref{eq:Lloopmax}) provides an approximate upper limit obtained by combining the screening and thermal-stability requirements. Keeping the screening correction genuinely perturbative requires a loop inductance appreciably smaller than this limit. More generally, imposing $\beta_L/4\leq\varepsilon d$, with $\varepsilon<1$, reduces the right-hand side of Eq.~(\ref{eq:Lloopmax}) by a factor $\varepsilon$.

For Al, $L_{\rm loop}$ includes a geometric part, $\simeq(2\mu_0a/\pi)[\ln(a/w)+1/2]$ for a square loop of side $a$ and line width $w$, i.e., $\simeq1$--$2\,$pH for $a\simeq1\,\mu$m, and a kinetic part, $\hbar R_\square/\pi\Delta\simeq1\,$pH per square and per ohm of sheet resistance. Loops with $L_{\rm loop}\lesssim2\,$pH therefore require thick Al films ($\gtrsim100\,$nm), wide lines and holes of about one micrometer or smaller, while $1$--$5\,$pH is realistic for standard geometries.

\end{document}